\documentclass[a4paper,fleqn]{cas-dc}

\usepackage[numbers]{natbib}
\usepackage{subfig}
\usepackage{algorithm}
\usepackage{algpseudocode}
\algtext*{EndWhile}%
\algtext*{EndIf}%
\algtext*{EndFor}%

\usepackage{amsmath,amssymb,amsfonts}
\usepackage{graphicx}
\usepackage{textcomp}
\usepackage{tabularx}
\usepackage{xcolor}
\usepackage{booktabs}
\usepackage{array}
\usepackage{multirow}
\usepackage{multicol}
\usepackage{threeparttable}
\usepackage{siunitx}
\usepackage{rotating}
\usepackage{adjustbox}
\usepackage{mathrsfs, comment}

\usepackage[utf8]{inputenc}
\usepackage{pifont}

\usepackage{caption}

\newcommand{\sol}{Q-STEP}

\hypersetup{hidelinks}

\ExplSyntaxOn
\cs_set:Npn \__first_footerline:
  {
    {\small\itshape Author~manuscript}
    \int_compare:nNnT { \value{page} } = { 1 }
      { \quad {\small Journal~version~\href{https://doi.org/10.1016/j.future.2026.108959}{10.1016/j.future.2026.108959}} }
  }
\ExplSyntaxOff

\def\tsc#1{\csdef{#1}{\textsc{\lowercase{#1}}\xspace}}
\tsc{WGM}
\tsc{QE}
\tsc{EP}
\tsc{PMS}
\tsc{BEC}
\tsc{DE}

\begin{document}
\setlength{\textfloatsep}{10pt plus 2pt minus 2pt}
\setlength{\dbltextfloatsep}{10pt plus 2pt minus 2pt}
\setlength{\floatsep}{8pt plus 2pt minus 2pt}
\setlength{\dblfloatsep}{8pt plus 2pt minus 2pt}
\setlength{\emergencystretch}{1em}
\let\WriteBookmarks\relax
\def\floatpagepagefraction{1}
\def\textpagefraction{.001}

\title [mode = title]{Q-STEP: Scaling Distributed Quantum Execution via Depth-Aware Workload Decomposition}

\author[1,3]{Shuwen Kan}
\cormark[1]
\cortext[cor1]{Corresponding author at Fordham University, New York, NY, USA.}
\ead{sk107@fordham.edu}
\affiliation[1]{organization={Fordham University},
    city={New York},
    state={NY},
    country={USA}}

\author[1]{Panayiotis Christou}
\ead{pc33@fordham.edu}

\author[2]{Kaixun Hua}
\ead{khua@usf.edu}
\affiliation[2]{organization={University of South Florida},
    city={Tampa},
    state={FL},
    country={USA}}

\author[3]{Samuel Stein}
\ead{samuel.stein@pnnl.gov}
\affiliation[3]{organization={Pacific Northwest National Laboratory},
    city={Richland},
    state={WA},
    country={USA}}

\author[4]{Rajkumar Buyya}
\ead{rbuyya@unimelb.edu.au}
\affiliation[4]{organization={University of Melbourne},
    city={Melbourne},
    state={Victoria},
    country={Australia}}

\author[1]{Ying Mao}
\ead{ymao41@fordham.edu}

\begin{abstract}
Distributed quantum computing (DQC) can execute circuits beyond the operating envelope of a single quantum processor. Circuit cutting supports this model by decomposing circuits for independent execution and classical reconstruction, but exponential sampling overhead and cut-minimization objectives that ignore execution constraints limit its utility. We propose \sol~(Quantum Scaling Technique for Execution-aware Partitioning), which jointly optimizes cut placement, hardware feasibility, and workload orchestration for heterogeneous cloud QPUs. \sol{}\ minimizes a system-level execution surrogate that combines partition-specific sampling cost, subcircuit depth, and fixed job overhead. It integrates a hierarchical coarsening--refinement engine, a coupled width--depth feasibility model calibrated using IBM Quantum measurements, and an in-the-loop load-balancing scheduler. Across eight benchmark families, \sol{}\ achieves sub-second optimization in 75\% of evaluated cases and an average 66.9$\times$ speedup, with peaks up to 276$\times$, over \textit{Qiskit Addon Cutting} (QAC). In multi-worker settings, \sol{}\ reduces modeled execution overhead by an average of 8.59$\times$ over heterogeneity-blind partitioning on heterogeneous pools and by a median of 4.3$\times$ over FitCut on homogeneous pools. In the single-worker setting, it attains the lowest modeled overhead in 59.4\% of instances against QAC, FitCut and CutQC. A GHZ-80 case study on \texttt{ibm\_fez} evaluates an uncut reference and four independently produced plans through QPU execution and reconstruction. In one selected execution per method, \sol{}\ achieves the highest observed mean pairwise correlation ($0.479$) and the lowest measured pipeline time among the cut workloads ($9.7$\,s).

\end{abstract}


\shorttitle{}
\shortauthors{}

\maketitle

\section{Introduction}
\label{sec:introduction}

Quantum computing holds the potential to provide significant speedups for certain classically intensive workloads, including quantum machine learning~\cite{valdez2023review}, quantum chemistry~\cite{simons2023quantum}, and cryptography~\cite{gidney2025factor}. Despite these theoretical advantages, a substantial scalability gap persists between the resource demands of these high-impact applications and the capabilities of current quantum processors. Existing devices remain constrained by limited qubit counts, imperfect control, and finite coherence times. QuClassi uses quantum state fidelity for classification~\cite{stein2022quclassi}, and QuGAN uses it to train a generative adversarial network~\cite{stein2021qugan}. In quantum chemistry, OptiPESS uses GPU acceleration and adaptive iteration and shot budgets for potential energy surface scans~\cite{christou2026optipess}. Distributed quantum computing (DQC) addresses this scalability gap by orchestrating computation across multiple quantum devices. One approach is to construct modular, smaller-scale quantum processors and interconnect them via quantum communication channels. However, building high-fidelity quantum interconnects remains a significant engineering challenge. A complementary and more immediately deployable alternative is to adopt a hybrid quantum-classical computing approach, in which classical and quantum resources are combined to evaluate circuits that exceed the practical limits of current devices.

\begin{figure}
    \centering
    \includegraphics[width=0.90\linewidth]{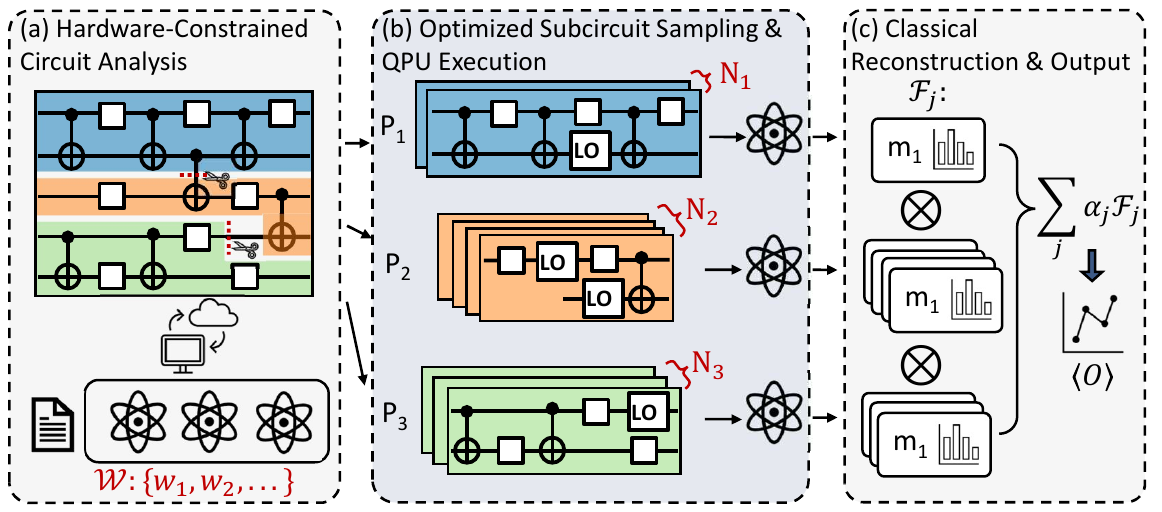}
    \caption{General workflow for quantum circuit execution with QPD-based partitioning. (a) The input circuit is analyzed to select cut locations and form partitions \(\{P_1,P_2,P_3\}\) under hardware constraints \(\mathcal{W}=\{w_1,w_2,\ldots\}\). (b) Each partition is expanded into a set of local-operation (LO) subcircuit variants with shot budgets \(\{N_1,N_2,N_3\}\) and executed on available QPUs. (c) Classical post-processing combines the weighted measurement outcomes \(\sum_j \alpha_j \mathcal{F}_j\) to reconstruct the target observable \(\langle O\rangle\).}
    \label{fig:circuit_cutting}
\end{figure}

In particular, Quantum Circuit Cutting (QCC)~\cite{Tang_2021, mitarai2021constructing,peng2020simulating} decomposes a large quantum circuit into smaller subcircuits that can be executed independently on separate devices and subsequently recombined through classical post-processing. This software-driven approach enables scalable execution across loosely coupled or even disconnected quantum resources. As shown in Fig.~\ref{fig:circuit_cutting}, the QCC pipeline consists of three primary stages: (1) Partitioning, in which the global circuit is analyzed to identify cut locations and generate subcircuits; (2) Execution, where multiple variants of each subcircuit are executed on quantum hardware to collect measurement statistics; and (3) Reconstruction, where results are classically recombined. By partitioning circuits into fragments for independent execution, QCC allows complex workloads to be distributed across a cluster of processors, enabling the execution of circuits that far exceed the physical qubit capacity of any single hardware node.

Despite its potential, QCC’s practical deployment is hindered by a sampling overhead that grows exponentially with the number of cuts. While recent theoretical studies have proposed novel decomposition methods to reduce overhead factors~\cite{schmitt2024cutting, brenner2023optimal, piveteau2023circuit,harada2024doubly,harrow2024optimalquantumcircuitcuts, ufrecht2023cutting}, abstract overhead reduction does not always translate to practical performance. Recent theoretical insights reveal that in multi-partition scenarios (three or more subcircuits), sampling overhead becomes highly imbalanced and partition-specific among subcircuits rather than uniform~\cite{peng2020simulating, nakamura2025improved}. This demonstrates that simply minimizing the total number of cuts is an insufficient proxy for the true execution cost in a distributed system.

The transition from theoretical overhead reduction to practical system performance is further complicated by differences in execution models. Emerging quantum--HPC systems integrate QPUs alongside classical compute nodes and manage them as scarce, schedulable resources. \sol{} targets deployments where a site resource manager allocates a pool of QPUs to a workload so that independent circuit fragments can run concurrently~\cite{slysz2025multiqpu}. Within the allocation, \sol{} chooses where to cut the circuit and how to distribute fragment shots across eligible QPUs. Each execution batch can incur a fixed setup cost in addition to the time spent running its shots. For example, IBM Quantum Runtime estimates usage as a fixed overhead per sub-job, which includes loading the payload into the control electronics, plus a per-shot cost determined by circuit duration and repetition delay~\cite{ibm_quantum_estimate_runtime}. Grouping shots into fewer batches reduces repeated setup costs, while splitting shots across QPUs can relieve the busiest device. \sol{} weighs this trade-off during cut selection.

Prior circuit cutting approaches primarily optimize theoretical metrics such as total sampling overhead~\cite{Tang_2021} or bottleneck subcircuits~\cite{nakamura2025improved, kan2024scalablecircuitcuttingscheduling}, often assuming idealized execution settings such as a single QPU or unconstrained parallelism. However, these approaches are largely decoupled from the cloud-based execution model, where a subcircuit can be split across multiple jobs, and where batching behavior, job granularity, and heterogeneous resource availability significantly influence end-to-end execution efficiency. These observations motivate an execution-aware formulation that explicitly incorporates hardware feasibility constraints and scheduling dynamics into the partitioning process,  so the planner can choose cuts for the QPUs in the allocation.

In this paper, we propose \sol{}\ (Quantum Scaling Technique for Execution-aware Partitioning), an execution-aware framework for quantum circuit cutting and distributed workload orchestration. 

Building on FitCut's graph search~\cite{kan2024scalablecircuitcuttingscheduling}, \sol{} uses quasiprobability decomposition to consider both gate and wire cuts. This expands the search space and changes the shot demand of each fragment. FitCut uses wire-cut count as a proxy for sampling overhead. \sol{} estimates the shots required by each fragment using the types and locations of the selected cuts and the target estimation error. These estimates determine the workload the scheduler evaluates.

\sol{} targets an allocated pool of QPUs that can execute independent fragment batches concurrently. FitCut checks whether a fragment fits within a worker's qubit capacity. \sol{} also applies a worker-specific width--depth constraint to account for depth-related loss of execution quality. It can split a fragment's shots across eligible QPUs and evaluates the resulting assignments during cut search. This lets the search keep cuts that reduce the modeled load on the busiest worker, even when doing so adds a cut. Specifically, our contributions are as follows:

\begin{itemize}
    \item {\raggedright \textbf{Execution-aware formulation:}  For an allocated QPU pool with concurrent execution, we formulate circuit cutting as a joint optimization over cut placement and workload orchestration using a system-level objective that captures sampling cost, subcircuit depth, and job-level overhead, calibrated using IBM Quantum measurements.\par}

    \item \textbf{Depth-aware hardware constraint:} We introduce a coupled width--depth constraint as a hardware feasibility filter that extends beyond traditional width-only constraints, and support it with depth estimation using a dependency-DAG during partition refinement.

    \item \textbf{Hierarchical hybrid-cut search with in-the-loop scheduling:} We develop a multilevel coarsen--refine partitioning engine that jointly explores wire and gate cuts with an in-the-loop divisible load scheduler, using a two-stage strategy of LPT placement followed by iterative bottleneck relief.

    \item \textbf{Comprehensive evaluation:} We evaluate \sol{}\ across diverse benchmark circuits and execution regimes, including hardware calibration and an end-to-end GHZ-80 execution case study. The planner achieves up to a 276$\times$ reduction in classical cut-finding time and substantial reductions in modeled system execution overhead, particularly for deep, serialized circuits.
\end{itemize}

\section{Background and Motivation}
\label{sec:background}

\subsection{Quantum Circuits, Gates, and Execution}

A qubit is a two-level system whose state $|\psi\rangle = \alpha|0\rangle + \beta|1\rangle$, with $\alpha, \beta \in \mathbb{C}$ and $|\alpha|^2 + |\beta|^2 = 1$, can be a superposition of its basis states; an $n$-qubit state lives in a $2^n$-dimensional Hilbert space. Quantum programs are circuits of unitary gates followed by measurement. Single-qubit gates manipulate individual qubit states; for example, Hadamard ($H$) creates a superposition from a computational-basis state. Multi-qubit gates such as the controlled-NOT (CNOT) create entanglement. Because entangling gates couple qubits across the circuit, they are the primary challenge for partitioning, distributed execution, and circuit cutting.

\subsection{Execution Challenge in Noisy Intermediate-Scale Quantum (NISQ)}
Two primary metrics define circuit execution: width (the number of qubits required simultaneously) and depth (the number of sequential gate layers). Width determines if a circuit fits on a specific processor, while depth influences the noise and decoherence accumulated during execution.
In the Noisy Intermediate-Scale Quantum (NISQ) era, devices are constrained by finite coherence times and high gate error rates. A circuit may be feasible in width but impractical in depth, or it may exceed the available qubit count of any single device. This tension motivates decomposition methods such as circuit cutting to reduce the size of executable fragments while managing the resulting classical orchestration overhead.

\subsection{Quantum Circuit Cutting (QCC)}
Quantum circuit cutting (QCC) is a technique used to decompose a large quantum circuit into a set of smaller subcircuits that can be executed independently on hardware with limited qubit counts~\cite{Tang_2021, mitarai2021constructing, Mitarai_2021overhead, lowe2023fast}. As illustrated in Fig.~\ref{fig:circuit_cutting}, the workflow transitions from identifying cut locations (partitioning) to executing localized subcircuit variants (execution) and finally aggregating measurement statistics (reconstruction). QCC is generally categorized into wire cutting and gate cutting by the nature of the decomposition.

\subsubsection{Wire Cutting}
Wire cutting severs the temporal continuity of a qubit's state-transfer channel by decomposing the identity operation $\mathcal{I}$ between upstream and downstream gates~\cite{Tang_2021, kan2024scalablecircuitcuttingscheduling}. The interrupted channel is replaced by a set of measure-and-prepare operations: the upstream fragment is measured in a designated basis, and the downstream fragment is initialized accordingly. This allows different temporal segments of the original circuit to be executed on separate processors, reducing the width required by a QPU.

\subsubsection{Gate Cutting}
Gate cutting targets two-qubit gates such as CNOT or CZ by replacing an entangling quantum channel with a linear combination of local single-qubit operations~\cite{Mitarai_2021overhead, brenner2023optimal}. To analyze the cost of such cuts, a two-qubit unitary $U$ is written through the Weyl decomposition~\cite{kraus2001optimal}:
\begin{equation}
U = (K_1 \otimes K_2) \exp\left(i \left[a\, XX + b\, YY + c\, ZZ\right]\right) (K_3 \otimes K_4),
\label{eq:weyl}
\end{equation}
where $K_i \in SU(2)$ are local unitaries. Since local unitaries do not contribute to the cutting overhead, the key object is the entangling core, $U_{\mathrm{ent}} = \exp(i[a\,XX + b\,YY + c\,ZZ])$. Decomposing this core into a sum of local tensor-product operations removes the need to execute the entangling interaction directly across the cut.

\subsection{Quasiprobability Decomposition and Sampling Costs}
Wire cutting and gate cutting can both be expressed under the Quasiprobability Decomposition (QPD) framework~\cite{temme2016error, brenner2023optimal}. In this representation, the non-local channel $\mathcal{E}$ introduced by a cut is written as a linear combination of local, hardware-realizable operations $\{\mathcal{F}_j\}$:
\begin{equation}
\mathcal{E}(\rho) = \sum_{j} \alpha_j \mathcal{F}_j(\rho),
\label{eq:qpd}
\end{equation}
where $\alpha_j \in \mathbb{R}$ are quasiprobability coefficients. Because these coefficients can be negative, reconstruction increases estimator variance. The L1 norm, $\kappa = \sum_j |\alpha_j|$, is the main variance-amplification factor for a cut. A wire cut incurs $\kappa = 4$~\cite{brenner2023optimal}, while the value for a gate cut depends on the specific unitary: a CNOT gate yields $\kappa = 3$, whereas controlled rotations produce angle-dependent costs. The L2 term, $\tau = \sum_j \alpha_j^2$, captures how a cut affects other partitions in a multi-partition decomposition.

Traditionally, the total sampling overhead for $K$ cuts was modeled as
$N_{\text{tot}} \propto \frac{1}{\epsilon^2}\prod_{j=1}^{K}\kappa_j^2$,
where $\epsilon$ is the target estimation error. More recent multi-partition theory~\cite{nakamura2025improved} provides a tighter partition-specific bound. For a particular partition $c$, the shot requirement satisfies
\begin{equation}
\label{eq:Nc_def}
N_c \ge \frac{1}{\epsilon^2} \left(\prod_{j \in E_c}\kappa_j\right)^2 \prod_{k \in D_c}\tau_k,
\end{equation}
where $E_c$ is the set of cuts incident to partition $c$ and $D_c$ is the set of distal cuts. Incident cuts contribute quadratically, whereas distal cuts contribute linearly.

\textbf{Observation.} Sampling cost introduced by circuit cutting depends not only on the number of cuts, but also on their placement: quadratic
contributions from incident cuts versus linear distal terms can induce exponential, orders-of-magnitude differences in per-subcircuit sampling overhead.

\subsection{Hardware Constraints and Cloud Execution}
\subsubsection{Width, Depth, and Device Operating Envelope}
The primary hard constraint of a quantum processing unit (QPU) is its physical qubit capacity, which limits circuit width. A second, softer constraint is circuit depth: longer circuits accumulate gate and decoherence errors, and wider circuits often suffer from increased control complexity and crosstalk~\cite{knill2008randomized, gambetta2012characterization}. Quantum Volume (QV)~\cite{cross2019validating, baldwin2022re} is a hardware benchmarking metric that evaluates a quantum device’s capability through the combined effect of circuit depth and width (i.e., depth $\times$ width), indicating the largest circuits the processor can reliably execute.

The relative impact of width and depth, however, depends on the underlying hardware modality. For example, superconducting platforms are typically more sensitive to circuit depth due to shorter coherence times and higher gate error rates, whereas trapped-ion systems generally exhibit lower gate errors and longer coherence times, making them more tolerant to deeper circuits but still constrained by other factors such as connectivity and operation time.

For circuit-cutting execution planning, a joint width--depth constraint provides an aggregate, device-dependent feasibility filter.

\subsubsection{\texorpdfstring{QPU Allocation and Batched Execution}{QPU Allocation and Batched Execution}}
\label{subsec:qpu_allocation}

In a quantum--HPC system, the site or workflow manager can allocate a pool of QPUs to a workload. When the allocation provides concurrent access, independent circuit fragments can run on different QPUs within a common execution window. The Slurm-managed PCSS cluster demonstrated asynchronous circuit execution on two physical QPUs~\cite{slysz2025multiqpu}. Slurm's Hierarchical Resources (HRES) plug-in interface gives integrations such as QRMI a way to check device readiness and arrange QPU access on supported backends~\cite{schedmd2026hres}.

Modern quantum cloud platforms expose job-based execution models in which users submit one or more circuits along with a specified number of shots. In this setting, backend-side overheads at the job level are often comparable to, or even larger than, the raw shot execution time. Empirical studies show that a job includes not only repeated circuit executions but also fixed costs associated with loading programs, configuring control electronics, and performing initialization and calibration~\cite{ma2025understanding}. To amortize these costs, providers support batching multiple subexperiments into a single job, making execution efficiency dependent not only on sampling complexity but also on how workloads are grouped and submitted.

For IBM Quantum Runtime~\cite{ibm_quantum_estimate_runtime}, job cost is quantified by Qiskit Runtime usage, which reflects the execution time of a job on quantum hardware and can be approximated as:
$T_{\text{exec}} = T_{\text{overhead}} + \left( t_{\text{rep}} + t_{\text{circuit}} \right) \cdot N_{\text{exec}}$,
where $T_{\text{overhead}}$ denotes the per-sub-job overhead (e.g., payload loading), $t_{\text{rep}}$ is the repetition delay for state preparation, $t_{\text{circuit}}$ is the circuit execution time, which is strongly correlated with circuit depth, and $N_{\text{exec}}$ is the number of executions (shots). In practice, a job may be divided into multiple sub-jobs if it exceeds backend limits, in which case the overhead cost is incurred for each sub-job.

Quantinuum Nexus estimates the execution cost of an H2 circuit in Hardware Quantum Credits (HQCs), with a fixed charge per submitted circuit and an operation-weighted charge that scales with the number of shots~\cite{quantinuum_workflow_2025,quantinuum_h2_credits}. The circuit cost is given by
$C_{\mathrm{HQC}} = 5 + \frac{N_{1q} + 10\,N_{2q} + 5\,N_{m}}{5000} \cdot N_{\text{exec}}$,
where the constant term represents a fixed baseline cost. Here, $N_{1q}$, $N_{2q}$, and $N_{m}$ denote the number of single-qubit gates, two-qubit gates, and measurement operations, respectively, and $N_{\text{exec}}$ is the number of executions. Unlike IBM Quantum, this cost is expressed in credits rather than time and may additionally depend on dynamic program behavior (e.g., conditional branches).

IBM Quantum's time estimate and Quantinuum's credit estimate both combine a fixed term with a circuit-dependent per-shot term. This motivates system-level models that account for job granularity, batching, and repeated subcircuit execution, rather than relying solely on sampling overhead.
HybridQC models control, communication, and scheduling costs across hybrid systems and distinguishes QPU occupancy from cloud wall-clock latency~\cite{christou2026hybridqc}.

\textbf{Observation.} Consequently, the end-to-end performance of circuit cutting depends not only on theoretical sampling complexity, but also on how subcircuit variants are grouped, split, and assigned across available resources. A useful execution model must jointly capture (i) sampling overhead from cutting, (ii) feasibility under width--depth hardware constraints, and (iii) job-level batching behavior in cloud-based quantum platforms.

\subsection{Motivation}
The preceding observations expose a gap between the theoretical formulation of circuit cutting and its deployment in a cloud-based execution environment. A partition may be attractive under an abstract cut metric yet still be infeasible because it exceeds the usable depth of a target device, or inefficient because the resulting workload is badly imbalanced across the available workers. These issues become more pronounced in heterogeneous settings where different QPUs offer different operating envelopes.

These considerations motivate an execution-aware circuit-cutting framework that jointly accounts for cut placement, partition-specific sampling cost, width-depth feasibility, and job-level execution behavior. The objective is to identify a feasible cut set whose execution profile matches the target distributed system.

\section{Related Work}
\label{sec:related}

Relevant research spans four closely related topics: reducing circuit-cutting overhead, automating cut selection, orchestrating cut workloads across multiple processors, and partitioning computation for modular or distributed quantum architectures.

\textbf{QCC overhead reduction, QPD-based and LOCC-based optimization:} Early work in circuit cutting, particularly wire cutting by Peng et al. and Tang et al.~\cite{peng2020simulating,Tang_2021}, focuses on decomposing identity channels into orthonormal operator bases, requiring full state reconstruction from subcircuit evaluations. In contrast, gate cutting by Mitarai et al.~\cite{mitarai2021constructing,Mitarai_2021overhead} is formulated using quasiprobability decomposition (QPD), which enables direct estimation of observables without reconstructing the full quantum state, aligning more closely with practical quantum algorithm requirements.

A substantial body of subsequent work aims to reduce the statistical sampling overhead introduced by QPD-based reconstruction.
(1) Approaches based on local operations and classical communication (LOCC) enable coordination between subcircuits, where the construction of one subcircuit can conditionally depend on measurement outcomes from another, thereby reducing reconstruction cost~\cite{lowe2023fast,brenner2023optimal,piveteau2023circuit,harada2024doubly}. Such capabilities have been experimentally demonstrated in multi-processor settings with real-time classical links~\cite{carrera2024combining}. However, LOCC is not supported in current cloud-based quantum platforms, where subcircuits must be executed independently and coordination is limited to offline post-processing.

(2) QPD-based optimization often targets joint-cut scenarios, where multiple cuts between two subcircuits are performed in parallel to reduce overall sampling overhead. In particular, work on gate cutting by Schmitt et al. and Ufrecht et al.~\cite{schmitt2024cutting,PhysRevA.109.052440} shows that, for arbitrary two-qubit unitaries, allowing classical communication does not reduce the optimal overhead; instead, improvements arise from joint-cut strategies that exploit structure across a bipartition. However, both LOCC-based methods and QPD-based optimizations are primarily formulated for bipartite circuit decompositions and do not directly address more general multi-partition execution settings.

(3) Recent works improve pre- and post-processing efficiency by optimizing measurement and reconstruction. For example, Li et al.~\cite{li2024efficient} group Pauli observables into commuting sets to reduce the number of subcircuits and shots, while Chen et al.~\cite{chen2023efficient,chen2023online} identify “golden cutting points” which produce negligible basis elements and reduce reconstruction cost. ShotQC~\cite{chen2024enhanced} reduces sampling overhead by adaptively allocating shots across subcircuits according to their contribution to estimator variance, and by exploiting additional degrees of freedom in the cut decomposition. Unlike \sol{}, ShotQC considers execution on a single device and operates after the cut locations are fixed, reducing the shots required for a given cut set, whereas \sol{}\ selects the cut set itself, and with it the width and depth of each partition, under hardware feasibility and execution cost across multiple heterogeneous workers. These approaches remain focused on subcircuit-level optimization and do not address system-level execution or scheduling.

\textbf{Automated cut search and hardware-aware partitioning.}
Another line of work studies how to identify cut locations automatically.
    (1) \textit{Solver-based methods}: Tang et al.~\cite{Tang_2021} propose CutQC, which formulates circuit cutting as a mixed-integer programming (MIP) problem for wire cutting, but incurs high computational cost as the search space grows. Brandhofer et al.~\cite{brandhofer2023optimal} extend this to hybrid cutting using satisfiability modulo theories (SMT), while Pawar et al.~\cite{pawar2024qrcc} propose an ILP-based formulation with improved efficiency and support for qubit reuse. (2) \textit{Heuristic methods}: The Qiskit Addon Cutting (QAC)~\cite{qiskit-addon-cutting} employs a Dijkstra-style best-first search to avoid exhaustive exploration. Graph-based approaches can further reduce the problem to NP-hard partitioning and apply scalable heuristics, such as FitCut~\cite{kan2024scalablecircuitcuttingscheduling}, Nakamura et al.~\cite{nakamura2025improved}, and TensorQC~\cite{tang2025tensorqc}. Ren et al.~\cite{ren2024hardware} co-design gate cutting with compilation to reduce final circuit depth. CiFold condenses repeated circuit modules into a smaller graph before searching for cuts~\cite{kan2025cifold}. While these methods improve cut quality and feasibility, they largely optimize structural or sampling objectives and do not explicitly consider system-level execution or cloud-based constraints.

\textbf{Distributed execution and orchestration of cut workloads: }Recent systems work highlights that cut circuits must be orchestrated across multiple computational resources. Qdislib~{\cite{tejedor2025distributed}} provides a runtime framework that integrates quantum execution with classical HPC resources (CPU/GPU), enabling parallel execution and reconstruction of cut subcircuits across heterogeneous platforms. Its scheduling is handled dynamically at runtime via PyCOMPSs, rather than being co-optimized with cut selection. Qdislib therefore decides {\emph{where}} each subcircuit executes, but inherits the subcircuit set it is given: the total sampling overhead {$N_c$}, together with the width and depth of every partition, is already fixed once the cut set has been chosen. \sol{}\ acts one stage earlier and determines that set under an execution-aware objective, so that the workload such a runtime dispatches is already balanced against the target worker pool. The two are therefore complementary rather than competing, and a partitioning produced by \sol{}\ can be dispatched by Qdislib's PyCOMPSs runtime without significant modification to either system. Cut\&Shoot~{\cite{bisicchia2024cutshoot}} enables distributed execution through policy-driven allocation of subcircuit shots across multiple NISQ devices. It allocates shots for a supplied cut set, while \sol{}\ optimizes cut placement jointly with workload assignment. ECLIPSE jointly partitions circuits, allocates EPR pairs, and schedules subcircuits across connected workers to balance sampling overhead and communication noise~\cite{du2026eclipse}.

\textbf{Application-specific circuit cutting optimization:} Li et al.~\cite{li2024case} optimize circuit cutting for variational quantum algorithms by leveraging known subcircuit Pauli structures to reduce reconstruction cost. Gentinetta et al.~\cite{gentinetta2024overhead} propose ansatz designs that are more amenable to circuit cutting, along with overhead-aware cutting strategies. Wu et al.~\cite{wu2026cutvqacodesigningcircuitcutting} further explore co-design between variational ansatz and circuit cutting to improve efficiency. Bechtold et al.~\cite{bechtold2023investigating} study the application of circuit cutting to QAOA for Max-Cut workloads, while Yang et al.~\cite{yang2024understanding} analyze the limitations of circuit cutting for fault-tolerant-relevant algorithms.

\textbf{Distributed compilation and modular quantum architectures:} A related but distinct line of work studies partitioning for modular quantum systems connected via quantum interconnects~\cite{dou2025larqucut,burt2026multilevel,andres2024distributing}. In these settings, the dominant objective is to reduce quantum communication overhead (e.g., EPR pair usage) across nodes. CCMap uses hardware calibration data to guide partitioning and routing on coupler-connected QPUs, penalizing noisy inter-chip gates~\cite{du2027ccmap}. In contrast, circuit cutting eliminates the need for quantum interconnects at the cost of classical reconstruction and sampling overhead. Thus, although both approaches use graph-partitioning techniques, they target fundamentally different execution models and optimization objectives.

Our previous work, FitCut~\cite{kan2024scalablecircuitcuttingscheduling}, is the closest predecessor. FitCut addresses heterogeneous worker assignment for wire-cut-only decompositions and optimizes a structural objective centered on minimizing cut count under width constraints. Q-STEP extends this setting along four key dimensions: (i) supporting both wire and gate cuts, (ii) optimizing an execution-aware cost model tailored to cloud-based execution rather than relying on cut count, (iii) incorporating width--depth feasibility instead of width-only constraints, enabled by efficient depth estimation through a dual-graph representation during partitioning, and (iv) integrating scheduling within the optimization loop to directly minimize system-level execution overhead. In our evaluation, we demonstrate gains over FitCut.

\section{Problem Formulation}
\label{sec:problem_formulation}

\begin{figure}
    \centering
\includegraphics[width=0.90\linewidth]{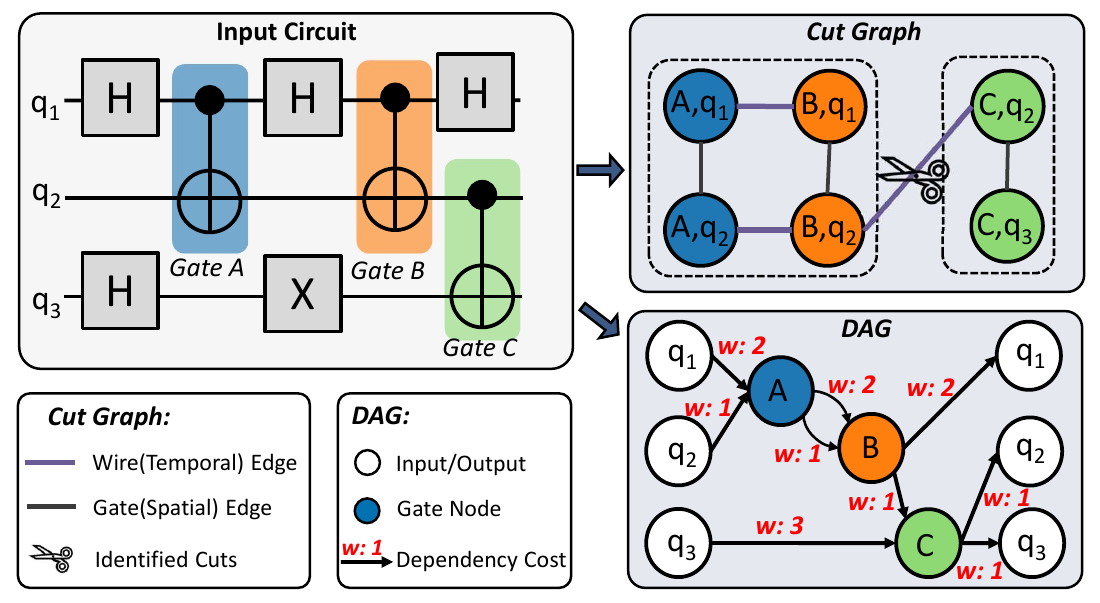}
\caption{Graph representations used for two-level circuit cutting. From an input circuit (left), a cut graph (top right) is constructed in which vertices represent gate--qubit incidences and edges represent either wire continuity or two-qubit interactions; dashed boxes indicate candidate subcircuits and the scissor marks a selected cut edge. A weighted execution DAG (bottom right) is also derived over the same subcircuits, where edge weights $w$ capture dependency cost, such as intervening single-qubit work, for scheduling and cost estimation.}
    \label{fig:Graph_Transfer}
\end{figure}

In this section, we formally define the execution-aware circuit cutting problem. Given a global quantum circuit $\mathcal{C}$ and a set of available workers (QPUs) $\mathcal{W} = \{w_1, w_2, \dots, w_m\}$, our goal is to identify a partitioning strategy into a set of partitions $\mathcal{P} = \{P_1, P_2, \dots, P_k\}$ and an assignment of these partitions to workers that minimizes the execution cost.

\subsection{Circuit Representation}
As shown in Fig.~\ref{fig:Graph_Transfer}, we represent the quantum circuit $\mathcal{C}$ using two graph structures with complementary roles: a directed graph for temporal dependence and depth estimation, and an undirected graph for cut selection.

\subsubsection{Dependency DAG ($\mathcal{G}_{dag}$)}
\label{subsec:formulation_dag}
To facilitate efficient depth estimation during partitioning, we model the temporal structure of the circuit as a weighted directed acyclic graph, $\mathcal{G}_{dag}=(V_{dag},E_{dag},\omega_{dag})$.
\begin{itemize}
    \item \textbf{Vertices ($V_{dag}$):} Each vertex $v \in V_{dag}$ represents a two-qubit gate operation in $\mathcal{C}$. Single-qubit gates are not represented as separate nodes; instead, they are absorbed into edge weights.
    \item \textbf{Edges ($E_{dag}$):} A directed edge $e=(u,v)$ exists if gate $v$ is the immediate two-qubit successor of gate $u$ on at least one shared qubit.
    \item \textbf{Weights ($\omega_{dag}$):} Each edge $(u,v)$ carries a positive integer weight that represents the number of circuit layers between the two two-qubit gates. Concretely, the weight equals $1$ plus the number of intervening single-qubit gates on the shared-qubit path.
\end{itemize}

For any partition $P \subseteq V_{dag}$, let $\mathcal{G}_{dag}[P]$ be the induced subgraph. The partition depth is defined as the weighted critical-path length:
$d(P)=\max_{\pi \in \mathrm{Paths}(\mathcal{G}_{dag}[P])}\sum_{e \in \pi}\omega(e)$,
where $\pi$ is a directed path in the induced subgraph.

\subsubsection{Weighted Cut Graph ($\mathcal{G}_{cut}$)}
\label{subsect:cut_graph}
To identify cut locations, we model the spatial and temporal connectivity of the circuit as an undirected weighted graph, $\mathcal{G}_{cut}=(V,E,\Omega)$, following common circuit-partitioning formulations~\cite{brenner2023optimal, nakamura2025improved, brandhofer2023optimal}: \textbf{(1) Vertices ($V_{cut}$):} Each vertex corresponds to one interaction point of a two-qubit gate. For a two-qubit gate $g$ acting on qubits $q_i$ and $q_j$, we create two vertices, $v_{g,i}$ and $v_{g,j}$.
\textbf{(2) Edges ($E_{cut}$):} The graph contains gate edges and wire edges. A gate edge $e=(v_{g,i},v_{g,j}) \in E_{gate}$ links the two pins of gate $g$, and cutting it induces a gate cut. A wire edge $e=(v_{g,i},v_{g',i}) \in E_{wire}$ links consecutive gate incidences on the same qubit line, and cutting it induces a wire cut.
   \textbf{(3) Weights ($\omega_{cut}$):} Motivated by the multi-partition shot bound in~\cite{nakamura2025improved}, each edge $e \in E_{cut}$ is assigned a pair $\omega(e)=(\kappa_e,\tau_e)$, where $\kappa_e$ and $\tau_e$ are the L1 and L2 terms of the corresponding quasiprobability decomposition, as defined through Eq.~\eqref{eq:weyl} and Eq.~\eqref{eq:qpd}. A partitioning strategy $\mathcal{C}$ is defined as a $k$-way partition of $V$ into disjoint subsets $\{P_1,P_2,\dots,P_k\}$. The induced cut set is
$E_{\mathrm{cut}}(\mathcal{C})=\{(u,v)\in E \mid u \in P_i,\; v \in P_j,\; i\neq j\}$.
This cut set directly determines the incident cuts $E_c$ and distal cuts $D_c$ used to compute the partition-specific shot requirements in Eq.~\eqref{eq:Nc_def}.

\subsection{Hardware Constraints and Feasibility}
\label{subsec:hardware_constraint}
Each worker $w \in \mathcal{W}$ is characterized by a qubit capacity $K_w$ and a volumetric budget $V_w$. A partitioning strategy is feasible only if each partition $P$ satisfies both the width and width--depth constraints of at least one worker to which it can be assigned:
\[
\begin{aligned}
\operatorname{width}(P) &\le K_w,\\
\operatorname{width}(P)\times\operatorname{depth}(P) &\le V_w.
\end{aligned}
\]

The second constraint uses $V_w$ as a hardware-feasibility surrogate to incorporate circuit depth beyond width, reflecting that deeper circuits may become harder to execute reliably, especially at larger scales. It abstracts away backend-specific factors such as routing overhead and calibration effects. The parameter can be adapted to different hardware modalities; for example, on platforms with longer coherence times and lower depth sensitivity (e.g., trapped-ion systems), it can be set sufficiently high, effectively reducing to a width-dominated constraint. In this work, it serves as a lightweight guideline to avoid partitions becoming overly deep while remaining feasible in width.

\subsection{Optimization Objective and Cost Model}
\label{subsec:allocated_pool}

Given an allocated pool of QPUs that can execute independent fragment batches concurrently, \sol{} jointly selects cuts and assigns shots to eligible workers. Its objective, $\mathcal{L}_{\mathrm{sys}}$, is the modeled load on the busiest QPU, including depth-weighted shot demand and fixed batch setup overhead. Classical circuit preparation, queue wait, and reconstruction contribute separately to end-to-end time. Monetary cost depends on vendor pricing. The planning objective uses the same fixed-plus-per-shot structure as the provider estimates described in Section~\ref{subsec:qpu_allocation}, with depth as a hardware-agnostic proxy for circuit duration.

\subsubsection{Scheduling Variables}
Given an assignment $\mathcal{A}$ from partitions to workers, each partition $P$ may distribute its required shots $N_P$ across multiple workers. Here, scheduling refers to the assignment of partition-level execution jobs to available quantum workers in the system, as studied in prior work on quantum job scheduling~\cite{luo2025adaptive, ravi2021adaptive}.  Let $n_{P,w}$ denote the shots of partition $P$ executed on worker $w$, so that $\sum_w n_{P,w}=N_P$. Here $N_P$ is determined from Eq.~\eqref{eq:Nc_def}, and we additionally impose a system-level cap $S$ on the number of workers that can share one partition to avoid excessive fragmentation.

\subsubsection{Execution Cost with Splitting Overhead}
In practical job-based cloud environments, executing a partition incurs both variable quantum work and fixed job overhead. We model the load on worker $w$ as
$\mathcal{L}(w)=\sum_{P \in \mathcal{P}}\left(n_{P,w}\cdot d(P)+\mathbb{I}(n_{P,w}>0)\cdot\lambda\right)$,
where $d(P)$ is the partition depth, $\lambda$ is the fixed cost for loading and preparing a batch, and $\mathbb{I}(\cdot)$ is the indicator function. The system execution overhead is defined by the bottleneck worker:
\begin{equation}
\label{eq:unified_objective}
\min_{\mathcal{C},\mathcal{A}} \mathcal{L}_{sys}
=
\min_{\mathcal{C},\mathcal{A}}
\left(\max_{w \in \mathcal{W}}\mathcal{L}(w)\right).
\end{equation}

A backend-aware extension could transpile candidate fragments for each eligible QPU during cut search and replace circuit depth with the estimated duration of the scheduled native operations, including routing. Multiplying the estimated time per shot by the assigned shot count and adding the batch setup time would give a worker load in seconds. Taking the maximum of these loads would estimate the completion time of the concurrent quantum stage.

This objective accounts for both subcircuit depth and fixed job overhead, coupling cut selection with workload balancing. It favors distributing high-cost partitions to avoid bottlenecks while penalizing unnecessary fragmentation through $\lambda$. In single-worker settings, it reduces to a depth-aware total-cost objective; the same formulation also accommodates heterogeneous execution.

\section{Solution Design}

\begin{figure*}
    \centering
    \includegraphics[width=0.82\linewidth]{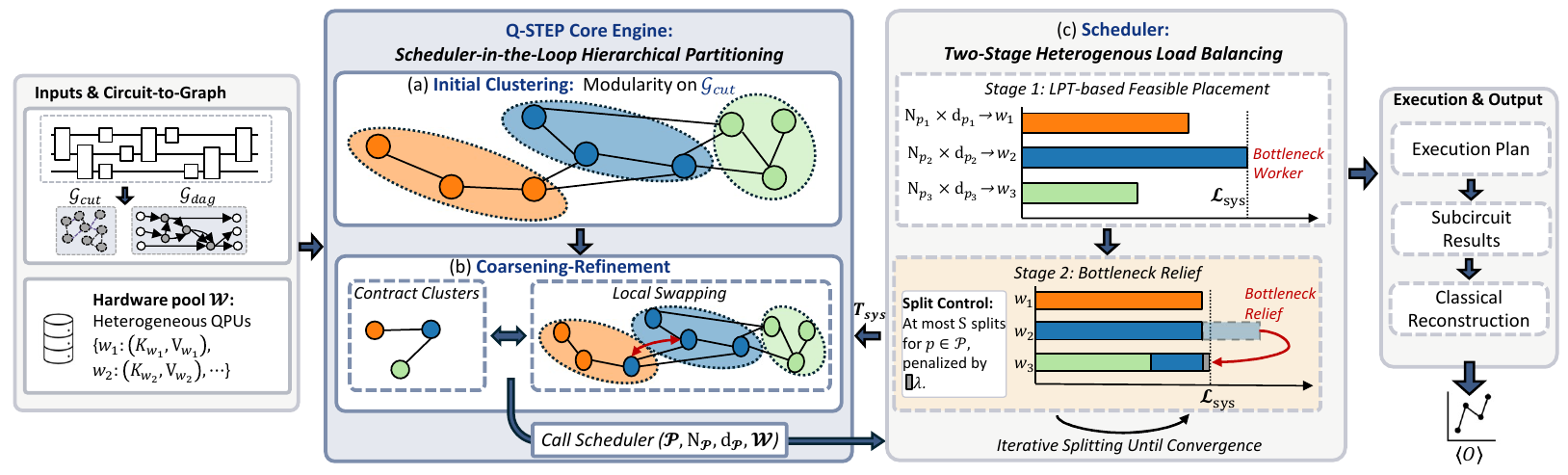}
    \caption{System overview of \sol{}. The input circuit is converted into a weighted cut graph \(\mathcal{G}_0\) and a dependency DAG. \sol{}\ seeds an initial partition \(\mathcal{P}_0\) via modularity-based clustering, then iteratively performs coarsening (cluster contraction) and refinement on a reduced partition graph, accepting moves only if they preserve hardware feasibility and reduce the scheduler-evaluated system execution overhead \(\mathcal{L}_{\mathrm{sys}}\). The scheduler applies a two-stage heuristic: LPT-based feasible placement followed by iterative bottleneck relief through limited shot splitting with penalty \(\lambda\). The output is an optimized partitioning \(\mathcal{P}^*\) and a shot-to-worker assignment \(\mathcal{A}\) for execution on heterogeneous QPUs.}
    \label{fig:sys}
\end{figure*}

This section presents \sol{}'s hierarchical multi-level partitioning and scheduling framework (Fig.~\ref{fig:sys}).

\subsection{Algorithm Framework}
\sol{}\ employs a coarsening-refinement algorithm that operates across multiple granularities. As detailed in Algorithm~\ref{alg:hierarchical_partitioning}, the framework consists of three primary phases: (1) an initial bootstrapping phase using graph-based community detection~\cite{blondel2008fast} to obtain a coarse partitioning; (2) hierarchical multi-level refinement on the resulting reduced partition graph; and (3) execution-aware scheduling across a heterogeneous pool of workers.

\begin{algorithm}[t]
\caption{Hierarchical Execution-Optimized Partitioning}
\label{alg:hierarchical_partitioning}
\footnotesize
\begin{algorithmic}[1]
\Require Quantum circuit $\mathcal{Q}$, worker pool $\mathcal{W}$, error tolerance $\epsilon$
\Ensure Optimized partition assignment $\mathcal{P}^*$ and schedule $\mathcal{A}$
\State $\mathcal{G}_0 \leftarrow \mathcal{G}_{cut}(\mathcal{Q})$ \Comment{Section~\ref{subsect:cut_graph}}
\State $\mathcal{P}_0 \leftarrow \text{Init\_Partition}(\mathcal{G}_0)$ \Comment{Phase 1: Seed clustering}
\State $\mathcal{L} \leftarrow 0$; $\textit{improving} \leftarrow \text{True}$
\While{$\mathcal{L} < \mathcal{L_{\max}}$ \textbf{and} $\textit{improving}$}
    \State $\mathcal{G}_{L+1} \leftarrow \text{Contract}(\mathcal{G}_L, \mathcal{P}_L)$ \Comment{Construct reduced graph}
    \State $\mathcal{P}_{L+1} \leftarrow \text{Refine}(\mathcal{G}_{L+1}, \mathcal{P}_L, \mathcal{W})$ \Comment{Phase 2: Execution-aware moves}
    \State \textbf{if} $\text{Cost}(\mathcal{P}_{L+1}) \ge \text{Cost}(\mathcal{P}_L)$ \textbf{then} $\textit{improving} \leftarrow \text{False}$
    \State $\mathcal{L} \leftarrow \mathcal{L} + 1$
\EndWhile
\State $\mathcal{P}^* \leftarrow \text{Recover}(\mathcal{P}_L)$
\State $\mathcal{A} \leftarrow \text{Schedule}(\mathcal{P}^*, \mathcal{W}, \epsilon)$ \Comment{Phase 3: Two-stage scheduling}
\State \Return $\mathcal{P}^*, \mathcal{A}$
\end{algorithmic}
\end{algorithm}

\subsection{Initial Bootstrapping}
The purpose of initialization is to provide a structurally coherent starting point before the more expensive execution-aware refinement begins. To mitigate the combinatorial complexity of the search space, we bootstrap partitioning using community detection~\cite{blondel2008fast, clauset2004finding}. The cut graph $\mathcal{G}=(V,E,w)$ is partitioned by maximizing modularity:
$M = \frac{1}{2m} \sum_{i,j} \left[ A_{ij} - \frac{k_i k_j}{2m} \right] \delta(c_i, c_j)$,
where $A_{ij}$ is the adjacency weight between nodes $i$ and $j$, and $k_i$ denotes node degree. High modularity tends to isolate regions of repeated qubit reuse, thereby producing a strong initial partition with a relatively small wire-cut burden.

Community detection has been shown to be effective for generating high-quality initial clusterings~\cite{kan2024scalablecircuitcuttingscheduling, nakamura2025improved}. In addition, modularity optimization is computationally efficient due to its inherently local nature, allowing the framework to scale to large quantum circuits. Furthermore, within the context of the multi-partition sampling bound, the quadratic contribution of the $\kappa$ factors identifies them as the primary drivers of the multiplicative sampling overhead. By configuring the interaction graph edge weights to represent these $\kappa$ values, the initial partitioning phase effectively minimizes the main contributors to classical post-processing costs.

\subsection{Hierarchical Coarsening-Refinement}
\label{subsec:phase2_refinement}
The central challenge is that $\mathcal{L}_{sys}$ is a global, non-decomposable objective: a local partition change can affect shot distribution and shift system bottlenecks. Q-STEP addresses this by performing most of the search on a reduced partition graph, enabling efficient evaluation of execution-aware moves.

As shown in Fig.~\ref{fig:sys} and Algorithm~\ref{alg:refine_reduced}, \sol{}\ employs a hierarchical coarsen--refine strategy. It first contracts operation clusters to reduce search dimensionality, then progressively uncoarsens the graph while applying stochastic refinement. During this phase, targeted gate-level swaps further adjust subcircuit boundaries. This multilevel design improves efficiency by reducing the evaluation space and helps avoid poor local optima versus gate-level search.

\subsubsection{Graph Coarsening and Depth Calculation}
At each level $l$, \sol{}\ constructs a reduced graph $\mathcal{G}_{l+1}$ by contracting clusters from the previous level into single nodes. Node attributes aggregate qubit footprint, gate set, and depth for the cluster, while edges capture inter-partition connectivity with weights representing the total cutting cost between partitions.

However, the cut graph $\mathcal{G}_{cut}$ is inherently undirected and does not encode the temporal dependencies required for accurate depth calculation. To address this, \sol~maintains a parallel directed acyclic graph (DAG) representation, $\mathcal{G}_{\text{dag}}$. Each node $u \in \mathcal{G}_{l+1}$ corresponds to a set of nodes in the original circuit DAG, forming a cluster $P_u$.

The depth $d(P_u)$ of each partition is computed via weighted topological traversal on the induced subgraph $\mathcal{G}_{\text{dag}}[P_u]$, where the critical path distance is updated as $\text{dist}[v] = \max(\text{dist}[v], \ \text{dist}[u] + \omega(u,v))$ for each edge $(u,v) \in E(\mathcal{G}_{\text{dag}}[P_u])$, with $\omega(u,v)$ representing the execution time of gate $v$ given dependency $u$ as described in Section~\ref{subsec:formulation_dag}.

By evaluating partition depth on the reduced DAG rather than the full gate sequence, \sol~achieves high-frequency depth estimation while maintaining computational efficiency for large-scale quantum workloads.

\subsubsection{Stochastic Local Refinement}
The refinement process, detailed in Algorithm~\ref{alg:refine_reduced}, iterates through the nodes in a randomized order to prevent cyclic behavior and ensure a diverse exploration of the solution space. For each node $u$, \sol{}\ evaluates a migration from its current partition $P_{\text{old}}$ to a neighboring partition $P_{\text{target}}$. A move is committed only if each modified partition remains within the physical eligibility set $\mathcal{F}_w$ of at least one worker $w \in \mathcal{W}$ (Section~\ref{subsec:hardware_constraint}) and the scheduler reports a strictly lower $\mathcal{L}_{\text{sys}}$ (Eq.~\ref{eq:unified_objective}). The latter condition ensures that any increase in sampling overhead from additional cuts is offset by improved load balancing or reduced subcircuit depth.

Furthermore, \sol{}\ identifies opportunities for {partition merging}. If combining two neighboring partitions remains feasible for a single worker and reduces $\mathcal{L}_{\text{sys}}$, the algorithm collapses the partitions, effectively pruning the cut-count in regions of low entanglement density.

\begin{algorithm}[t]
\caption{Execution-Aware Reduced Graph Refinement}
\label{alg:refine_reduced}
\footnotesize
\begin{algorithmic}[1]
\Require Reduced Graph $\mathcal{G}_{L+1}$, Worker Pool $\mathcal{W}$, Precision $\epsilon$
\Ensure Refined Partition State $\mathcal{P}_{L+1}$
\State $\textit{improvement} \leftarrow \text{True}$
\While{$\textit{improvement}$}
    \State $\textit{improvement} \leftarrow \text{False}$
    \State $\mathcal{U} \leftarrow \text{RandomShuffle}(\text{Nodes in } \mathcal{G}_{L+1})$
    \For{each node $u \in \mathcal{U}$}
        \State $P_{\text{old}} \leftarrow \text{CurrentPartition}(u)$
        \State $T_{\text{base}} \leftarrow \text{Schedule}(\mathcal{P}, \mathcal{W}, \epsilon).\mathcal{L}_{sys}$
        \State $\mathcal{N} \leftarrow \{P \mid \exists v \in P, (u,v) \in E(\mathcal{G}_{L+1})\}$
        \For{each $P_{\text{target}} \in \mathcal{N}$}
            \State \textbf{if} $\text{not Feasible}(P_{\text{target}} \cup \{u\}, \mathcal{W})$ \textbf{then} \textbf{continue}
            \State $\mathcal{P}' \leftarrow \text{TentativeMove}(u, P_{\text{old}}, P_{\text{target}})$
            \State $T_{\text{new}} \leftarrow \text{Schedule}(\mathcal{P}', \mathcal{W}, \epsilon).\mathcal{L}_{sys}$
            \If{$T_{\text{new}} < T_{\text{base}}$}
                \State $\mathcal{P} \leftarrow \mathcal{P}'$; $T_{\text{base}} \leftarrow T_{\text{new}}$
                \State $\textit{improvement} \leftarrow \text{True}$
            \EndIf
        \EndFor
    \EndFor
\EndWhile
\State \Return $\mathcal{P}$
\end{algorithmic}
\end{algorithm}

\subsection{Execution-Aware Scheduler}
\label{subsec:scheduling}

Following partitioning, \sol{}\ maps subcircuit variants to workers through a divisible-load scheduling (DLS) framework~\cite{bharadwaj1996scheduling} with two stages:
\begin{enumerate}
    \item \textbf{Longest Processing Time (LPT)-based feasible placement~\cite{graham1969bounds}:} Partitions are sorted by total execution burden $N_P \times d_P$ and assigned greedily to the feasible worker with minimum current load. Partitions remain contiguous at this stage to avoid unnecessary splitting cost.
    \item \textbf{Iterative bottleneck relief:} \sol{}\ identifies the current bottleneck worker and evaluates whether migrating a shot fraction $\Delta n$ to an under-utilized feasible worker can reduce the global objective after accounting for the additional split penalty $\lambda$.
\end{enumerate}

The two-stage design reflects the execution objective: LPT provides a strong initial allocation, while the second stage refines bottlenecks through limited partition splitting, balancing efficiency and load.

\begin{algorithm}[t]
\caption{Execution-Aware Scheduling}
\label{alg:scheduling}
\footnotesize
\begin{algorithmic}[1]
\Require Partitions $\mathcal{P}$, shots $\{N_P\}$, depths $\{d_P\}$, workers $\mathcal{W}$, penalty $\lambda$
\Ensure Shot assignment $n_{P,w}$ minimizing $\max C(w)$
\State Sort $\mathcal{P}$ by $(N_P \cdot d_P)$ descending
\ForAll{$P \in \mathcal{P}$} \Comment{Stage 1: LPT placement}
    \State $\mathcal{W}_{\text{feas}} \gets \{w \in \mathcal{W} \mid P \text{ satisfies } (K_w, V_w) \text{ limits}\}$
    \State Assign $N_P$ to $w^* \in \mathcal{W}_{\text{feas}}$ with minimum $C(w)$
\EndFor
\Repeat \Comment{Stage 2: Bottleneck relief}
    \State $w_{\max} \gets \arg\max_w C(w); \textit{improvement} \leftarrow \text{False}$
    \ForAll{$P$ s.t. $n_{P,w_{\max}} > 0, w' \in \mathcal{W}_{\text{feas}} \setminus \{w_{\max}\}$}
        \State Calculate move $\Delta n$ to reduce $\max(C_{w_{\max}}, C_{w'})$
        \If{move reduces global execution overhead including $\lambda$}
            \State Update $\{n_{P,w}\}; \textit{improvement} \leftarrow \text{True}$; \textbf{break}
        \EndIf
    \EndFor
\Until{\textit{not improvement}}
\end{algorithmic}
\end{algorithm}

\section{Performance Evaluation}
\label{sec:evaluation}

In this section, we evaluate \sol~with two goals. First, we examine whether the assumptions behind this model are qualitatively consistent with observable behavior on a real cloud quantum platform. Second, we assess whether the proposed execution-aware formulation improves partition quality and scheduling decisions under the cloud-oriented system model introduced in Section~\ref{sec:problem_formulation}.

\subsection{Experimental Methodology}

\subsubsection{Workload Selection}

We evaluate \sol~using a set of benchmark circuits spanning a diverse range of algorithms and entanglement topologies, with some instances drawn from large-scale circuits of QASMBench~\cite{li2023qasmbench}: (1) Adder, (2) Bernstein-Vazirani (BV)~\cite{cross2017open}, (3) Hardware-Efficient Ansatz (HWEA)~\cite{leone2024practical}, (4) W state~\cite{fleischhauer2002quantum}, (5) GHZ state~\cite{zukowski1998quest}, (6) Ising model~\cite{iten2016quantum}, (7) Quantum k-Nearest Neighbors (kNN)~\cite{basheer2020quantum}, and (8) Quantum GAN (QuGAN)~\cite{stein2021qugan}.

\subsubsection{Implementation and Baselines}
The \sol{}\ pipeline is implemented in Python 3.9 using IBM Qiskit 2.6 and NetworkX 3.3. Classical computations were performed on an Intel Core Ultra 9 185H processor (16 cores, 22 threads) with a 2.5 GHz base frequency.

We compare \sol{}\ against three baselines. Qiskit Addon Cutting (QAC) v0.10.0~\cite{qiskit-addon-cutting} performs joint gate- and wire-cut search using a Dijkstra-style best-first search. FitCut~\cite{kan2024scalablecircuitcuttingscheduling} uses heuristic partitioning restricted to wire cutting. CutQC~\cite{Tang_2021} formulates automated wire cutting as a mixed-integer programming (MIP) optimization, for which we use IBM ILOG CPLEX Optimization Studio 22.1 as the solver.

\subsubsection{Evaluation Metrics}
We quantify performance using four primary metrics that characterize the efficiency of the classical search process and the resulting quantum resource requirements:
\begin{enumerate}
    \item \textbf{System Execution Overhead ($\mathcal{L}_{sys}$)}: As defined in Eq.~\ref{eq:unified_objective}, this metric represents the system-level execution-effort surrogate induced by the distributed workload under our execution model.
    \item \textbf{Algorithm Runtime}: The classical wall-clock time required to generate a valid execution plan, reflecting the scalability and search efficiency of the framework.

    \item \textbf{Cut Count}: The total number of gate and wire cuts identified, serving as a structural indicator of the decomposition strategy.
    \item \textbf{Sampling Overhead ($N_c$)}: The total sampling overhead required for quasiprobability reconstruction, determined via the multi-partition theoretical bound~\cite{nakamura2025improved}.
\end{enumerate}

The planning objective $\mathcal{L}_{sys}$, introduced in Section~\ref{sec:problem_formulation}, combines partition-specific shots, subcircuit depth, and fixed job overhead to compare candidate partitionings under a fixed system model. Measured hardware execution and pipeline times are reported separately in the hardware evaluation.

\subsubsection{Experimental Design}
The evaluation is organized into three primary dimensions to validate \sol{}'s performance from isolated algorithmic efficiency to end-to-end system orchestration:

 \textbf{Single-Worker:} We evaluate the core partitioning engine in a single-device setting to establish a baseline for classical search time and cut quality. This analysis is conducted on the full suite of eight benchmark circuits. In this setting, \sol{}\ is compared against both QAC~\cite{qiskit-addon-cutting} and FitCut~\cite{kan2024scalablecircuitcuttingscheduling}. This allows us to assess \sol{}'s ability to efficiently explore a hybrid gate--wire cut space compared to QAC, and quantify the overhead reduction achieved over the wire-only constraints of FitCut.

 \textbf{Multi-Worker:} This dimension evaluates \sol{}'s ability to minimize $\mathcal{L}_{sys}$ in distributed environments by co-optimizing partition boundaries with scheduling decisions. To analyze complex system dynamics, this evaluation focuses on a representative subset of four circuits: BV, Adder, HWEA, and W State. The multi-worker evaluation compares \sol{}\ against QAC, with QAC partitions scheduled using the \sol{}\ scheduler to ensure fair comparison across two scenarios. Homogeneous scaling uses identical workers to assess workload balancing and bottleneck prevention, while heterogeneous scaling uses workers with diverse hardware constraints to examine how hardware-aware load balancing assigns complex subcircuits to high-capacity workers.

 \textbf{Feature Analysis:} We perform controlled experiments on the same representative four-circuit subset to isolate the impact of \sol{}'s core technical innovations. We compare the two-stage Divisible Load Scheduling (DLS) logic against standard round-robin and greedy placement to quantify reductions in peak worker load. We also evaluate the impact of depth modeling through the coupled width--depth hardware constraint, $\text{width}(P) \times d(P) \leq V_w$, which limits subcircuits to the effective hardware coherence window.

\subsection{Hardware Validation on IBM Quantum}
\label{subsec:vw_calibration}

Two assumptions of the execution model are tested on the IBM backend \texttt{ibm\_fez}
(156 qubits): that a single budget $V_w$ on $width(P)\times depth(P)$
(Section~\ref{subsec:hardware_constraint}) separates circuits a device can usefully execute from
those it cannot, and that the surrogate $\mathcal{L}_{sys}$ tracks the execution time a cloud
provider actually charges. All circuit descriptors in this
subsection (width, depth and two-qubit gate count) are computed on the circuit as transpiled for
\texttt{ibm\_fez} (Qiskit optimisation level~1, fixed seed), that is, after decomposition to native
gates and routing. We executed 38 uncut circuits from eleven families at 9--80
qubits: BV, GHZ, W state, adder, HWEA, Ising, and the QASMBench families QPE, SECA, QEC, cat state
and multiply. Fidelity is the Hellinger fidelity against the ideal distribution, normalised against
the fully mixed state; a circuit is usable when it reaches $0.05$. Each circuit was run at 1024,
2048 or 4096 shots.

\begin{table}[t]
\renewcommand{\arraystretch}{0.90}
\centering
\caption{Candidate feasibility constraints on \texttt{ibm\_fez} at
cutoffs $F_{\min}=0.05$ and $0.10$. Each entry is FN/FP/$N$: false negatives, false positives and the 38 evaluated circuits. \emph{FixedWidth} applies the backend's 156-qubit physical capacity. For the other constraints, \emph{all} fits the threshold on all circuits; \emph{held}
fits on ten families and applies it to the eleventh.}
\label{tab:vw_calibration}
\scriptsize
\setlength{\tabcolsep}{2.7pt}
\begin{tabular}{lcccc}
\toprule
 & \multicolumn{2}{c}{$\boldsymbol{F_{\min}=0.05}$}
 & \multicolumn{2}{c}{$\boldsymbol{F_{\min}=0.10}$} \\
\cmidrule(lr){2-3}\cmidrule(lr){4-5}
\textbf{Constraint} & \textbf{All} & \textbf{Held} & \textbf{All} & \textbf{Held} \\
\midrule
FixedWidth (156)               & 0/17/38 & 0/17/38 & 0/21/38 & 0/21/38 \\
Depth                          & 4/3/38 & 5/5/38 & 2/4/38 & 8/3/38 \\
Two-qubit gate count           & 3/3/38 & 4/7/38 & 8/0/38 & 9/4/38 \\
\textbf{Width $\times$ depth}  & \textbf{1/2/38} & \textbf{2/2/38}
                               & \textbf{1/3/38} & \textbf{3/2/38} \\
\bottomrule
\end{tabular}
\end{table}

\begin{figure*}[t]
\centering
\includegraphics[width=0.82\linewidth]{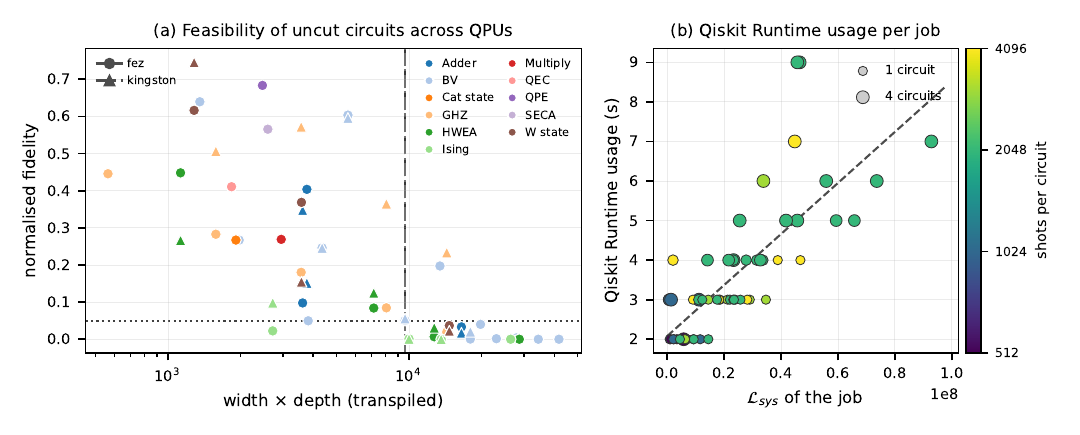}
\caption{Hardware validation on \texttt{ibm\_fez} and \texttt{ibm\_kingston}. (a) Normalised
fidelity of 38 uncut circuits on Fez and a prespecified 20-circuit Kingston subset spanning BV,
GHZ, W-state, HWEA, Ising and Adder, against transpiled width~$\times$~depth. Circles denote Fez,
triangles Kingston, the backend-specific vertical lines their fitted budgets (both
$V_w=9{,}630$), and the dotted horizontal line the usability cutoff $0.05$. (b) Fez Qiskit Runtime usage of the
benchmark and random-circuit jobs against their $\mathcal{L}_{sys}$ (the 10- and 18-circuit
benchmark jobs, 8 and 12\,s, are not shown); marker size gives the number of circuits in the job,
colour the shots per circuit, and the dashed line a linear fit over the 61 jobs shown.}
\label{fig:hw_validation}
\end{figure*}

\textbf{Feasibility rule.} Table~\ref{tab:vw_calibration} evaluates each candidate
constraint as a classifier. FixedWidth admits all 38 circuits because each fits within the device's
156 physical qubits; at the $0.05$ fidelity cutoff its 17 errors are therefore all false positives.
The width--depth product misclassifies only 3 circuits and places the budget at $V_w = 9{,}630$
(Fig.~\ref{fig:hw_validation}a). On the independently executed Kingston subset, the same fitted
boundary classifies 19 of 20 circuits correctly, compared with 14 of 20 for FixedWidth; the sole
error is the deliberately retained dense Ising instance. The product also transfers to circuit types it was not fitted on:
when the threshold is fitted on ten families and applied to the eleventh, as an algorithm faces an
unseen circuit, it misclassifies 4 of 38, against 7 for width and 10 and 11 for depth and two-qubit
gate count, whose scale differs between families. At a fixed
normalised-fidelity cutoff of $0.10$, routed width--depth remains the most accurate constraint,
with 4 of 38 errors when fitted on all circuits and 5 of 38 under family holdout, compared with
21 errors for FixedWidth in either evaluation. At a fixed
width of 60 qubits, measured fidelity falls from $0.60$ to $0.00$ as
depth grows, across circuits that a qubit-count constraint admits identically. The most
informative misclassification is in the Ising family, which has the densest two-qubit gates ($0.09$
per unit of width~$\times$~depth, at most $0.07$ elsewhere) and the lowest fidelity of any family;
its 16-qubit circuit fails ($0.022$) at only $2{,}720$. Within the family, fidelity still falls with
width~$\times$~depth, from $0.022$ to $0$: the rule ranks Ising circuits correctly but, counting
layers rather than two-qubit gates, overestimates their budget.

\textbf{IBM Qiskit Runtime usage and $\mathcal{L}_{sys}$.} For each job we compute
$\mathcal{L}_{sys}$ as in Eq.~\ref{eq:unified_objective}, with every circuit of the job treated as
one partition, $\sum_i (n_i d_i + \lambda)$, where $n_i$ is the shot count, $d_i$ the transpiled
depth and $\lambda=1$ as in the rest of the evaluation. The five benchmark jobs shown span 1 to 4
circuits and 1{,}024 to 8{,}192 total shots; to these we add 56 jobs of 15-qubit random circuits
run on the same backend, with 1 to 4 circuits and 512 to 4{,}096 shots per circuit. IBM Qiskit
Runtime usage is rank-correlated with $\mathcal{L}_{sys}$ over all 61 jobs (Spearman $\rho=0.81$,
$p<10^{-14}$): $\rho=0.89$ ($p<10^{-19}$) for the random-circuit jobs and $\rho=0.45$ ($p=0.45$) for
the five benchmark jobs, with linear-fit intercepts of $1.89$\,s and $2.17$\,s ($R^2=0.64$ and
$0.45$; Fig.~\ref{fig:hw_validation}b). Two departures from the model are visible. First, the
intercept is a fixed per-job cost of about two seconds in both sets, which $\lambda=1$ does not
capture; the small benchmark-only sample is not significantly rank-correlated, while the combined
fit over all 61 jobs has $R^2=0.61$. Second, in the
benchmark jobs the measured execution time per shot lies between 264 and 280\,$\mu$s, against a
default repetition delay of 250\,$\mu$s, and is highest for the deepest circuit (transpiled depth
826). At depths that satisfy $V_w$, the per-shot cost is therefore dominated by the repetition delay
and grows only weakly with depth, so usage follows shot count more closely than the depth-weighted
term of $\mathcal{L}_{sys}$: the single-circuit job holding the deepest circuit has a larger
$\mathcal{L}_{sys}$ than two of the multi-circuit jobs but uses less time. $\mathcal{L}_{sys}$ thus
ranks jobs consistently with Qiskit Runtime usage at the level of total workload while overweighting depth relative to shot count on this device.

\subsection{Single-Worker System}
\label{subsec:single_worker}

\begin{table*}[!t]
\renewcommand{\arraystretch}{0.90}
\centering
\caption{Circuit Partitioning Results: Side-by-Side Performance Comparison of QAC, Q-STEP, FitCut, and CutQC}
\label{tab:circuit_results_combined_cuts}
\small
\setlength{\tabcolsep}{2.6pt}
\resizebox{\textwidth}{!}{
\begin{tabular}{lc|cccc|cccc|cccc|cccc}
\toprule
\textbf{Circuit} & \textbf{Con} &
\multicolumn{4}{c}{\textbf{Time (s)}} &
\multicolumn{4}{c}{\textbf{Gate / Wire Cuts}} &
\multicolumn{4}{c}{\textbf{log($N_c$)}} &
\multicolumn{4}{c}{\textbf{log($\mathcal{L}_{sys}$)}} \\
\cmidrule(lr){3-6}
\cmidrule(lr){7-10}
\cmidrule(lr){11-14}
\cmidrule(lr){15-18}
& &
QAC & \sol{} & FitCut & CutQC &
QAC & \sol{} & FitCut & CutQC &
QAC & \sol{} & FitCut & CutQC &
QAC & \sol{} & FitCut & CutQC \\
\midrule

bv & 15 & 13.81 & 0.05 & \textbf{0.02} & 8.422 &
55 / 0 & 0 / 5 & - / 5 & \textbf{- / 4} &
124.87 & 10.86 & 10.86 & \textbf{8.11} &
127.71 & 13.36 & 13.45 & \textbf{10.88} \\

bv & 20 & 16.48 & 0.06 & \textbf{0.02} & 3.375 &
50 / 0 & \textbf{0 / 3} & \textbf{- / 3} & \textbf{- / 3} &
113.79 & 8.44 & 8.44 & \textbf{7.05} &
116.88 & 11.28 & 11.46 & \textbf{9.94} \\

bv & 25 & 4.70 & 0.08 & \textbf{0.02} & 1.1409 &
\textbf{0 / 2} & \textbf{0 / 2} & \textbf{- / 2} & \textbf{- / 2} &
6.87 & 8.44 & 6.87 & \textbf{5.77} &
10.12 & 11.17 & 10.09 & \textbf{8.93} \\

bv & 30 & 6.72 & 0.06 & \textbf{0.02} & 8.2649 &
\textbf{0 / 2} & \textbf{0 / 2} & \textbf{- / 2} & \textbf{- / 2} &
6.87 & 6.87 & 6.87 & \textbf{5.77} &
10.24 & 9.82 & 10.22 & \textbf{9.15} \\
\hline

adder & 15 & 15.74 & \textbf{1.41} & 4.28 & N/A &
44 / 0 & 2 / 12 & \textbf{- / 10} & N/A &
59.97 & 22.11 & \textbf{18.44} & N/A &
65.03 & 26.73 & \textbf{23.35} & N/A \\

adder & 20 & 12.95 & \textbf{1.41} & 4.27 & N/A &
33 / 0 & 1 / 8 & \textbf{- / 6} & N/A &
54.88 & 17.97 & \textbf{14.57} & N/A &
60.30 & 22.84 & \textbf{19.87} & N/A \\

adder & 25 & 17.03 & \textbf{1.23} & 6.00 & N/A &
22 / 0 & \textbf{0 / 6} & \textbf{- / 6} & N/A &
49.44 & \textbf{14.57} & \textbf{14.57} & N/A &
55.05 & \textbf{19.76} & 20.02 & N/A \\

adder & 30 & 17.16 & \textbf{1.14} & 4.45 & N/A &
22 / 0 & \textbf{0 / 4} & \textbf{- / 4} & N/A &
49.44 & \textbf{12.22} & \textbf{12.22} & N/A &
55.27 & \textbf{17.86} & 17.93 & N/A \\
\hline

hwea & 15 & 17.37 & \textbf{0.07} & 0.13 & 7.266 &
\textbf{4 / 0} & 5 / 0 & - / 5 & \textbf{- / 4} &
\textbf{8.02} & 8.87 & 10.86 & 8.11 &
\textbf{10.90} & 11.36 & 13.58 & 11.00 \\

hwea & 20 & 6.55 & \textbf{0.06} & 0.13 & 2.95 &
\textbf{3 / 0} & \textbf{3 / 0} & \textbf{- / 3} & \textbf{- / 3} &
\textbf{7.03} & \textbf{7.03} & 8.44 & 7.05 &
10.14 & \textbf{9.93} & 11.48 & 10.04 \\

hwea & 25 & 0.21 & \textbf{0.08} & 0.14 & 1.5 &
\textbf{2 / 0} & \textbf{2 / 0} & \textbf{- / 2} & \textbf{- / 2} &
\textbf{5.78} & \textbf{5.78} & 6.87 & \textbf{5.78} &
9.09 & \textbf{8.96} & 10.16 & 9.01 \\

hwea & 30 & 0.28 & 0.16 & \textbf{0.12} & 1.25 &
\textbf{2 / 0} & \textbf{2 / 0} & \textbf{- / 2} & \textbf{- / 2} &
\textbf{5.78} & \textbf{5.78} & 6.87 & \textbf{5.78} &
9.20 & \textbf{8.66} & 10.11 & 9.21 \\
\hline

w\_state & 15 & 24.82 & \textbf{0.16} & 0.24 & N/A &
\textbf{9 / 0} & \textbf{9 / 0} & - / 12 & N/A &
\textbf{13.63} & \textbf{13.63} & 20.22 & N/A &
17.05 & \textbf{16.99} & 23.40 & N/A \\

w\_state & 20 & 34.18 & \textbf{0.23} & 0.25 & 33.719 &
\textbf{7 / 0} & \textbf{7 / 0} & - / 8 & - / 8 &
\textbf{12.24} & \textbf{12.24} & 16.64 & 15.249 &
15.92 & \textbf{15.79} & 20.19 & 18.75 \\

w\_state & 25 & 31.38 & \textbf{0.23} & 0.25 & N/A &
\textbf{5 / 0} & \textbf{5 / 0} & - / 8 & N/A &
\textbf{10.58} & \textbf{10.58} & 16.64 & N/A &
14.49 & \textbf{14.43} & 20.16 & N/A \\

w\_state & 30 & 31.53 & \textbf{0.24} & 0.26 & 6.469 &
\textbf{5 / 0} & \textbf{5 / 0} & - / 6 & - / 6 &
\textbf{10.58} & \textbf{10.58} & 14.67 & 13.58 &
14.60 & \textbf{14.11} & 18.51 & 17.41 \\
\hline

ghz & 15 & 15.81 & 0.11 & \textbf{0.07} & 12.76 &
\textbf{4 / 0} & 5 / 0 & - / 5 & \textbf{- / 4} &
\textbf{6.41} & 7.08 & 10.86 & 8.1101 &
\textbf{9.03} & 9.52 & 11.50 & 10.75 \\

ghz & 20 & 10.00 & 0.10 & \textbf{0.06} & 3.14 &
\textbf{3 / 0} & \textbf{3 / 0} & \textbf{- / 3} & \textbf{- / 3} &
\textbf{5.65} & \textbf{5.65} & 8.44 & 7.05 &
8.56 & \textbf{8.48} & 9.89 & 9.89 \\

ghz & 25 & 0.36 & 0.10 & \textbf{0.07} & 1.38 &
\textbf{2 / 0} & \textbf{2 / 0} & \textbf{- / 2} & \textbf{- / 2} &
\textbf{4.68} & \textbf{4.68} & 6.87 & 5.77 &
\textbf{7.84} & 7.89 & 8.94 & 8.85 \\

ghz & 30 & 0.52 & 0.09 & \textbf{0.06} & 1.23 &
\textbf{2 / 0} & \textbf{2 / 0} & \textbf{- / 2} & \textbf{- / 2} &
\textbf{4.68} & \textbf{4.68} & 6.87 & 5.77 &
7.96 & \textbf{7.49} & 8.78 & 9.08 \\
\hline

ising & 15 & 9.63 & \textbf{0.21} & 0.39 & 17.89 &
8 / 0 & \textbf{0 / 4} & \textbf{- / 4} & \textbf{- / 4} &
11.53 & \textbf{8.11} & 9.72 & 8.11 &
13.83 & \textbf{10.19} & 10.41 & 10.41 \\

ising & 20 & 14.08 & \textbf{0.29} & \textbf{0.29} & 21.06 &
6 / 0 & \textbf{0 / 3} & \textbf{- / 3} & \textbf{- / 3} &
10.32 & 7.05 & 8.44 & \textbf{7.05} &
12.62 & \textbf{9.13} & 9.35 & 9.35 \\

ising & 25 & 0.59 & \textbf{0.20} & 0.30 & 6.59 &
\textbf{2 / 0} & \textbf{0 / 2} & \textbf{- / 2} & \textbf{- / 2} &
\textbf{4.68} & 5.77 & 6.87 & 5.77 &
\textbf{6.98} & 7.85 & 8.07 & 8.07 \\

ising & 30 & 0.99 & \textbf{0.18} & 0.32 & 3.73 &
\textbf{2 / 0} & \textbf{0 / 2} & \textbf{- / 2} & \textbf{- / 2} &
\textbf{4.68} & 5.77 & 6.87 & 5.77 &
\textbf{6.98} & 7.85 & 8.07 & 8.07 \\
\hline

knn & 15 & 19.34 & 0.71 & \textbf{0.06} & 272.5 &
104 / 0 & \textbf{0 / 4} & - / 5 & \textbf{- / 4} &
228.51 & \textbf{8.11} & 9.07 & 8.1101 &
233.07 & \textbf{12.22} & 12.27 & 12.31 \\

knn & 20 & 9.99 & 0.67 & \textbf{0.06} & 49.75 &
96 / 0 & \textbf{0 / 3} & \textbf{- / 3} & \textbf{- / 3} &
210.93 & \textbf{7.05} & \textbf{7.05} & \textbf{7.05} &
215.62 & \textbf{11.29} & 11.45 & 11.33 \\

knn & 25 & 0.81 & 0.87 & \textbf{0.07} & 4.5 &
\textbf{0 / 2} & \textbf{0 / 2} & \textbf{- / 2} & \textbf{- / 2} &
\textbf{5.77} & \textbf{5.77} & \textbf{5.77} & \textbf{5.77} &
10.42 & \textbf{10.21} & 10.42 & 10.42 \\

knn & 30 & 1.03 & 0.89 & \textbf{0.07} & 7.81 &
\textbf{0 / 2} & \textbf{0 / 2} & \textbf{- / 2} & \textbf{- / 2} &
\textbf{5.77} & \textbf{5.77} & \textbf{5.77} & \textbf{5.77} &
10.52 & \textbf{9.99} & 10.52 & 10.42 \\
\hline

qugan & 15 & 17.32 & \textbf{3.46} & 4.80 & N/A &
248 / 0 & 2 / 15 & \textbf{- / 16} & N/A &
408.74 & 26.63 & \textbf{26.46} & N/A &
414.08 & 31.16 & \textbf{30.94} & N/A \\

qugan & 20 & 12.69 & \textbf{1.80} & 6.78 & N/A &
238 / 0 & \textbf{12 / 0} & \textbf{- / 12} & N/A &
422.60 & \textbf{21.89} & \textbf{21.89} & N/A &
428.19 & \textbf{26.52} & 26.57 & N/A \\

qugan & 25 & 19.80 & \textbf{2.09} & 6.07 & N/A &
200 / 0 & \textbf{9 / 0} & \textbf{- / 9} & N/A &
425.11 & \textbf{19.41} & \textbf{19.41} & N/A &
430.90 & \textbf{24.07} & 24.14 & N/A \\

qugan & 30 & 30.98 & \textbf{2.09} & 5.27 & 79.3 &
210 / 0 & \textbf{6 / 0} & \textbf{- / 6} & \textbf{- / 6} &
453.04 & \textbf{16.64} & \textbf{16.64} & \textbf{16.64} &
447.08 & 21.62 & 21.79 & \textbf{21.53} \\

\bottomrule
\end{tabular}}
\medskip
\footnotesize
\textit{Note:} Most circuits use 70 qubits, except \texttt{ising} (66), \texttt{knn} (67), and \texttt{qugan} (71).
Gate/Wire cuts are reported as (Gate / Wire). FitCut and CutQC perform wire cuts only, so gate cuts are denoted as ``-''.
For CutQC, entries marked as N/A indicate that the solver reached the 300-second time limit without finding a feasible partition.
\end{table*}

\sol{} targets a pool of QPUs that can run fragment batches concurrently. The single-worker benchmark removes cross-worker placement and shot splitting to test whether \sol{}'s heuristic can produce competitive cut plans at a lower planning cost than CutQC's solver. The heterogeneous-pool evaluation in Section~\ref{subsec:heterogeneous_workers} assesses the gains from planning cuts and shot assignments jointly.
Table~\ref{tab:circuit_results_combined_cuts} compares \sol{}\ with QAC, FitCut, and CutQC on
eight circuits of 66--71 qubits under four capacity constraints ($K_w=15$--30). It reports
planning time, gate/wire cuts, sampling overhead, and the depth-aware system objective.

\textbf{Runtime.} \sol{}\ completes in under one second in 75\% of the 32 configurations.
Relative to QAC, its mean and median speedups are 66.9$\times$ and 15.0$\times$, and
its maximum is 276$\times$, occurring on BV at $K_w=15$ (0.05\,s versus 13.81\,s).
The gap between the mean and median reflects the right-skewed distribution of speedups over QAC.
FitCut's smaller wire-only search is sometimes faster on simple topologies, but
across all configurations \sol{}\ is 1.5$\times$ faster on average (median
1.1$\times$, max 4.9$\times$), so their planning costs are comparable.
CutQC's mixed-integer solver can certify optimality for its classical reconstruction-cost objective~\cite{Tang_2021}. At the 300-second limit, CutQC returned no plan in 9 of 32 configurations, while \sol{} returned a plan in all 32. Across the 23 configurations where both returned plans, CutQC took about 70 times as long to plan on average, using the mean of the paired time ratios.

\textbf{Cuts and sampling overhead.} FitCut and CutQC search only over wire cuts, while
QAC strongly favors gate cuts, returning gate-only plans in 87.5\% of cases and reaching 55
cuts on BV when $K_w\leq20$. \sol{}\ instead searches the hybrid gate--wire space under the
system objective. Wire-only methods nevertheless remain competitive when wire cuts align
with circuit topology, as seen on BV, Ising, and kNN. On the hardest topologies, \sol{}\
reduces $\log N_c$ relative to QAC by an average of 406 on QuGAN and 106 on kNN. The
advantage is also present in less extreme cases:
on Ising at $K_w=15$, $\log N_c$ falls from 11.53 to 8.11, and relative to FitCut the mean
reduction on W-state is 5.16 across the four capacities. These results show that local cut
preferences can produce globally expensive decompositions.

\textbf{System execution overhead.} The depth-aware objective distinguishes plans whose
sampling costs are similar but whose subcircuit depths differ. At W-state $K_w=30$, for
example, \sol{}\ and FitCut both obtain $\log N_c=10.58$, yet \sol{}\ reduces
$\log\mathcal{L}_{sys}$ from 18.51 to 14.11 by shifting work toward shallower subcircuits.

Among the 23 configurations where both \sol{} and CutQC returned plans, \sol{} had lower modeled sampling overhead in eight, matched the reported value in ten, and had higher overhead in five. Its modeled $\mathcal{L}_{sys}$ was lower in 17 of the 23 paired configurations. CutQC attained the overall minimum $\mathcal{L}_{sys}$ among the four compared planners in five configurations. The paired results establish competitive cut-plan quality, and the planning times and completion counts above characterize the search cost separately.

\subsection{Multi-Worker System Analysis}
\label{subsec:multi_analysis}

In this section, we extend our evaluation to multi-worker environments to assess \sol{}'s ability to orchestrate workloads across a pool of quantum resources. For all scheduling evaluations, we assign a uniform split penalty of 1 to any cross-worker assignment and restrict each subcircuit to be split across at most two workers to limit fragmentation and communication overhead.

To maintain the focus on experimentally viable results, we exclude instances where the baseline execution overhead exceeds $10^{30}$. Such cases occur for QAC on circuits including BV, Adder, and QuGAN as shown in Table.~\ref{tab:circuit_results_combined_cuts}. These outcomes suggest that the search heuristic may enter unfavorable regions of the solution space for certain circuit structures. Similar behavior has been independently observed in prior studies of QAC~\cite{nakamura2025improved}.

\subsubsection{Homogeneous Workers}

\begin{figure*}[!t]
    \centering

    \subfloat[Execution Overhead under Homogeneous Settings.]{
        \includegraphics[width=0.60\linewidth]{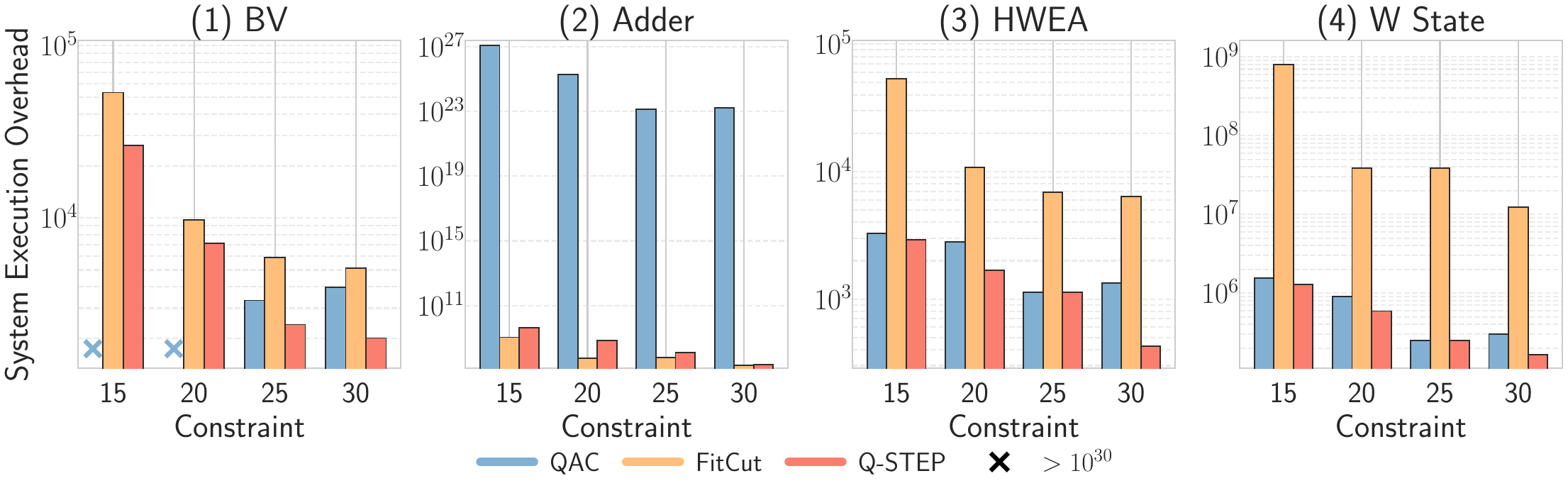}
        \label{fig:homo_scheduler_makespan}
    }

    \vspace{0.25em}

    \subfloat[Runtime under Homogeneous Settings.]{
        \includegraphics[width=0.60\linewidth]{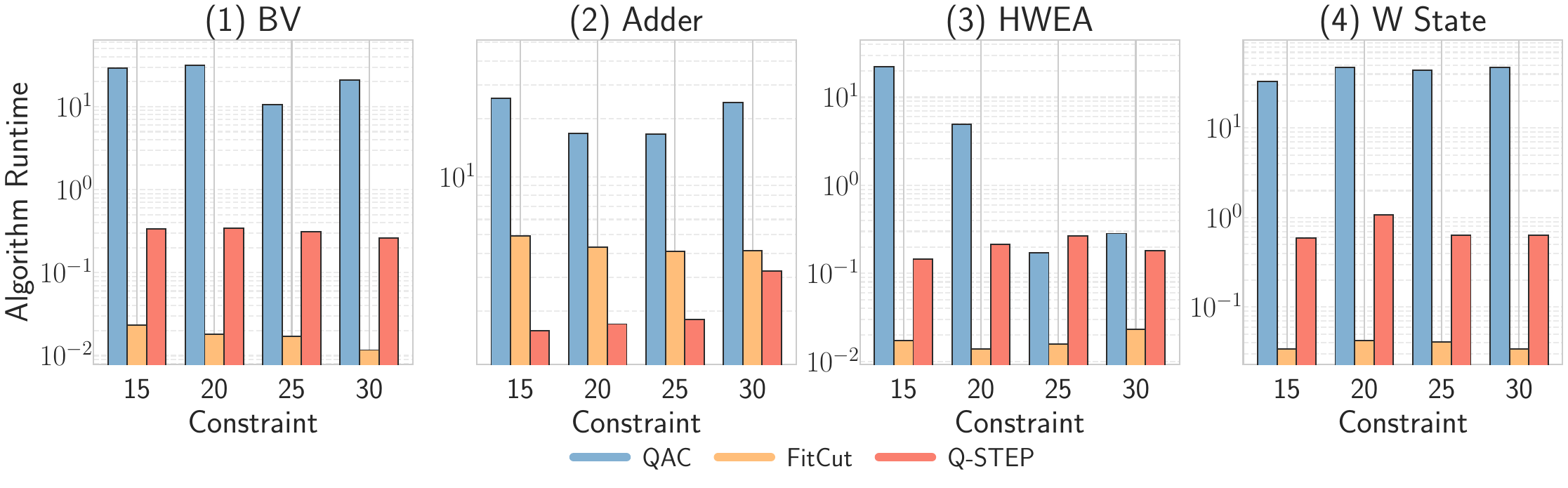}
        \label{fig:homo_scheduler_runtime}
    }

    \caption{
    Homogeneous multi-worker execution results for four benchmark circuits.
    Each column corresponds to one 70-qubit circuit, executed on a system with four identical workers.
    The x-axis shows the per-worker capacity constraint.
    The top row reports the system execution workload (log scale),
    while the bottom row shows the runtime of \sol~and QAC.}
    \label{fig:multi_worker_homogenous}
\end{figure*}

We first evaluate \sol~in a homogeneous environment where all available workers share identical resource constraints, simulating a cluster of uniform QPUs.  Here, we isolate the effect of partition quality independent of scheduling differences. Since existing frameworks such as Qiskit Addon Cutting (QAC) do not natively support multi-device scheduling, we apply the \sol~scheduler to QAC-generated partitions. Under this controlled setup, any observed differences in system performance can be attributed directly to how well each method generates execution-friendly partitions under the same scheduling policy. The results are detailed in Fig.~\ref{fig:multi_worker_homogenous}, where Fig.~\ref{fig:homo_scheduler_makespan} reports the \textbf{System Execution Overhead} ($\mathcal{L}_{\text{sys}}$), and Fig.~\ref{fig:homo_scheduler_runtime} illustrates the classical wall-clock runtime of the optimization algorithm.

\textbf{Mitigating System Bottlenecks via Structural Balancing:}
\sol~achieves the largest reduction in system execution overhead on the Adder circuit, with an improvement factor of \textbf{$7.1 \times 10^{16}$}. This dramatic gain is primarily driven by the reduction in number of cuts as shown in Table~\ref{tab:circuit_results_combined_cuts}. Importantly, \sol{}’s advantage persists even in scenarios where \sol~identifies an identical or even a larger number of cuts. For the BV circuit (excluding the 15- and 20-qubit constraints), as well as the HWEA and W-State benchmarks, \sol~reduces system execution overhead by average factors of \textbf{$1.68\times$}, \textbf{$1.72\times$}, and \textbf{$1.39\times$}, respectively.

This consistent performance gain stems from \sol{}’s ability to account for the non-uniform distribution of sampling overhead across subcircuits. Unlike depth-blind approaches, \sol{}’s refinement engine identifies subcircuit variants with high shot requirements and strategically minimizes their gate depth, thereby shifting the computational burden toward shallower variants and reducing overall execution time.

\textbf{Scalability:}
\sol~maintains a decisive advantage in classical optimization efficiency, which is critical for navigating the factorially growing search space induced by complex circuits and tight circuit-cutting constraints. While the QAC baseline requires between \textbf{10.6\,s and 33.0\,s} to identify a valid partition, \sol~consistently completes the entire partitioning and scheduling pipeline in up to \textbf{1.82\,s} across these configurations.

\begin{figure*}[t]
    \centering

    \subfloat[Execution Overhead under Heterogeneous Settings.]{
        \includegraphics[width=0.73\linewidth]{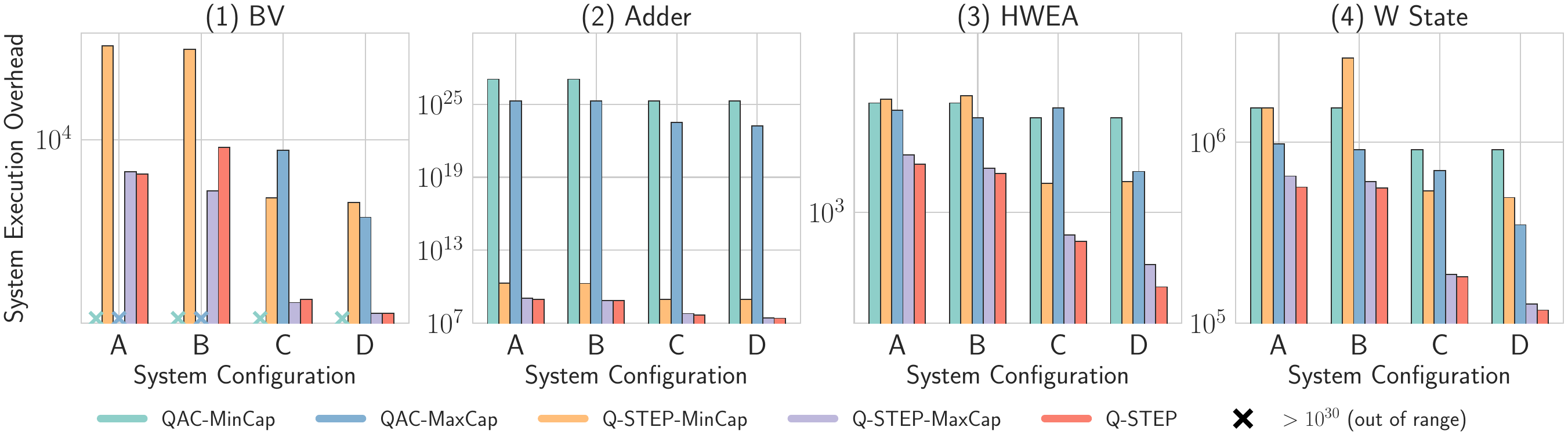}
        \label{fig:het_scheduler_makespan}
    }

    \vspace{0.25em}

    \subfloat[Runtime under Heterogeneous Settings.]{
        \includegraphics[width=0.73\linewidth]{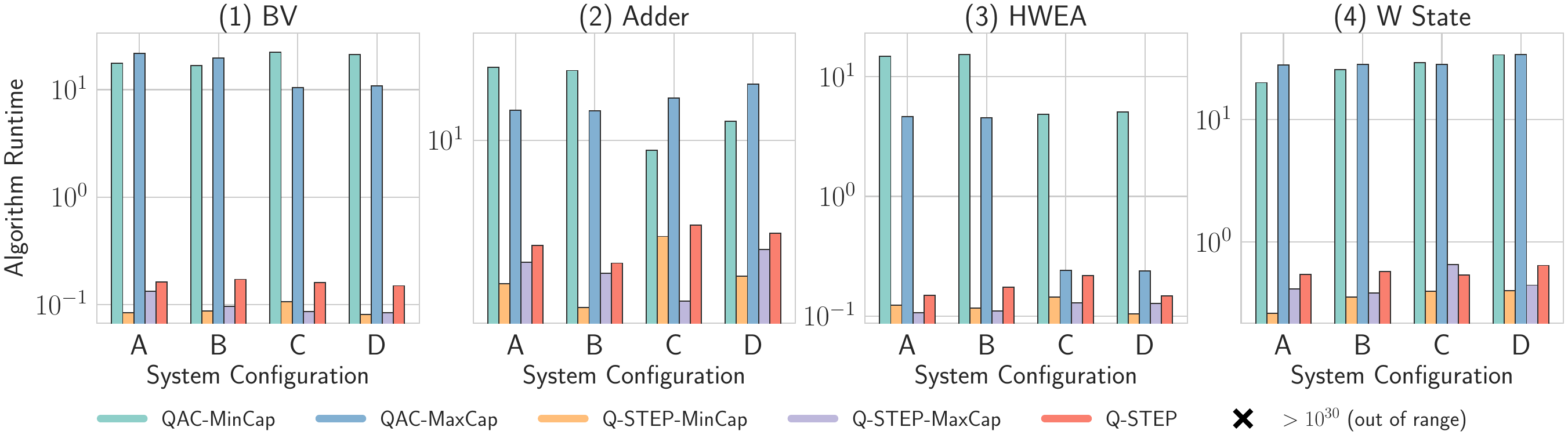}
        \label{fig:het_runtime}
    }

    \caption{Scheduling performance under heterogeneous system configurations for different circuit benchmarks. (a) Modeled QPU bottleneck load. (b) Algorithm runtime comparison.}
    \label{fig:multi_worker_het}
\end{figure*}

\subsubsection{Heterogeneous Workers}
\label{subsec:heterogeneous_workers}
The MinCap and MaxCap variants use the minimum and maximum worker capacities, respectively, as the partitioning constraint. QAC-MinCap/MaxCap applies this rule to Qiskit Addon Cutting, while \sol{}-MinCap/MaxCap applies it to the \sol~partitioning engine; both use the \sol~scheduler afterward.

The comparison between \sol{}-MinCap, \sol{}-MaxCap, and the native \sol~scheduler evaluates the effect of using the full worker pool during cut search under a shared shot assignment policy. In this setting, \sol~demonstrates the ability to intelligently distribute workloads across heterogeneous resources, whereas MinCap and MaxCap are constrained by fixed capacity assumptions. The comparison between {\textit{QAC-MinCap/MaxCap}} and {\textit{\sol{}-MinCap/MaxCap}} compares the two cut searches under the same fixed-capacity rules. Under the same scheduling policy, performance differences reflect the cut plans each method produces.

We evaluate four system configurations (A--D) representing various mixes of QPU types: \textbf{(1) Config A}: $[15, 15, 20, 20]$, \textbf{(2) Config B}: $[15, 20, 20, 20]$, \textbf{(3) Config C}: $[20, 20, 30, 30]$, \textbf{(4) Config D}: $[20, 20, 20, 30]$. Fig.~\ref{fig:multi_worker_het} presents the results across various heterogeneous configurations.

\textbf{System-Level Load Balancing under Heterogeneity:}
\sol{} lowers modeled bottleneck load relative to MaxCap in 14 of 16 configurations by successfully navigating the trade-offs between overall cut overhead and resource utilization. As in the homogeneous case, the most significant gains are observed in the Adder circuit, which represents the most challenging topology for partitioning. By identifying a heterogeneity-aware "middle path," \sol~reduces the overhead for the Adder by an average factor of {\textbf{25.1$\times$}} compared to the {\textit{MinCap}} baseline.

For other benchmarks, \sol~adapts partition sizes to the available workers. Across all evaluated configurations, \sol~achieves mean baseline-to-\sol{} load ratios of {\textbf{8.59}} for MinCap and {\textbf{1.06}} for MaxCap. When compared against the QAC framework, \sol~achieves a large reduction in execution overhead, with geometric mean load ratios of approximately $10^{16.6}$ for QAC-MinCap and $10^{9.9}$ for QAC-MaxCap. These ratios quantify modeled QPU bottleneck load within the specified allocations.

\textbf{Exponential Cut Overhead and Linear Underutilization (MinCap vs. MaxCap)} Our results indicate that the {MaxCap} strategy consistently outperforms {MinCap} in these configurations, occasionally even approaching the performance of \sol{}. This disparity is explained by the mathematical nature of circuit cutting overhead: {MinCap} tends to over-partition the circuit to ensure all resulting subcircuits fit the smallest worker in the pool and {MaxCap} configurations tend to under-partition, generating larger subcircuits that can only be assigned to the largest workers, leaving smaller workers idle. However, the additional cuts required by the {MinCap} strategy contribute to an \textbf{exponential} increase in sampling and execution overhead. In contrast, the idling workers resulting from the {MaxCap} strategy only increase the system execution overhead \textbf{linearly} by reducing parallel throughput.

\textbf{Sensitivity to Subcircuit Decomposition:} When a circuit decomposes into subcircuits that do not require the full capacity of the largest worker, different system configurations can exhibit identical performance.
For example, if a 70-qubit circuit is partitioned into fragments of sizes 30, 30, and 10, a heterogeneous configuration with two 30-qubit workers and one 20-qubit worker behaves equivalently to a system of three 30-qubit workers, since all subcircuits can be scheduled without resource contention.
Therefore, system-level performance is determined by the partition structure rather than the distribution of worker capacities.

\textbf{Scalability:}
Despite the increased complexity introduced by heterogeneity, \sol~maintains low classical optimization overhead.
As shown in Fig.~\ref{fig:het_runtime}, optimization runtimes remain within the range \textbf{0.1--3.67\,s} across all benchmarks and configurations.
In contrast, QAC-based baselines require between \textbf{9\,s and 34\,s} to complete optimization.
On average, \sol~is \textbf{14.2$\times$} faster than QAC at generating valid partitions and schedules.

Overall, these results demonstrate that heterogeneity-aware partition--scheduling co-design supports efficient planning for heterogeneous multi-QPU systems, and that \sol~provides a fast solution for such environments.

\subsection{Feature Analysis}

\subsubsection{Adaptive Depth Constraint Analysis}
\label{subsec:qv_analysis}

We evaluate \sol{}\ under a dynamic resource budget via the constraint $\text{width} \times \text{depth} \le QV_{\max}$, approximating the fidelity-limited execution envelope of near-term devices. Unlike prior cutting frameworks that enforce only qubit-count constraints~\cite{Tang_2021,qiskit-addon-cutting}, this model prevents partitions that are nominally feasible in width but exceed coherence-limited depth. The results are summarized in Table~\ref{tab:qv_results}.

\textbf{Effect of Entanglement Structure:} The results in Table~\ref{tab:qv_results} show that circuit compressibility under cutting is strongly dictated by entanglement structure. For parallel-heavy circuits such as BV and HWEA, increasing $QV_{\max}$ yields a smooth reduction in cuts and sampling overhead. For example, doubling $QV_{\max}$ from 128 to 256 for BV reduces wire cuts by 37.5\%, resulting in an $\sim 8\times$ reduction in $N_c$. This behavior indicates that such circuits are well suited for distributed execution on clusters of small QPUs. In contrast, the ripple-carry adder exhibits a sharp threshold effect. For $QV_{\max}\le256$, the cut configuration and sampling cost remain unchanged, reflecting a structural lower bound imposed by long-range dependencies. Only when $QV_{\max}$ reaches 1024 does the algorithm identify a substantially better partition, reducing cuts and $\log N_c$ from 52.12 to 31.20. This highlights that for deeply serialized arithmetic circuits, circuit cutting becomes viable only once local execution capacity exceeds a critical threshold. The W-state circuit illustrates the importance of cut type. As $QV_{\max}$ increases, \sol{}\ aggressively replaces gate cuts with localized execution, reducing $\log N_c$ by nearly an order of magnitude. This demonstrates that for highly nonlocal entanglement patterns, increasing depth allowance is often more effective than increasing width.

\textbf{Scalability:}
Across all benchmarks, classical optimization time remains stable (sub-second in all cases), validating the scalability of the multilevel formulation.

\begin{table}[htbp]
\renewcommand{\arraystretch}{0.90}
\centering
\caption{Depth Constrained Partitioning Results}
\label{tab:qv_results}
\resizebox{\columnwidth}{!}{%
\begin{tabular}{lccccc}
\toprule
\textbf{Circuit} & \textbf{QV} & \textbf{Time (s)} & \textbf{Cuts} & \textbf{log(Nc)} & \textbf{log($\mathcal{L}_{sys}$)} \\
\midrule
bv & 128 & 0.063 & 0 / 8 & 13.88 & 16.06 \\
bv & 256 & 0.069 & 0 / 5 & 10.86 & 13.36 \\
bv & 512 & 0.116 & 0 / 3 & 8.44 & 11.28 \\
bv & 1024 & 0.075 & 0 / 2 & 6.87 & 9.57 \\
\hline
hwea & 128 & 0.057 & 8 / 0 & 11.02 & 13.17 \\
hwea & 256 & 0.093 & 4 / 0 & 8.02 & 10.67 \\
hwea & 512 & 0.077 & 3 / 0 & 7.03 & 9.93 \\
hwea & 1024 & 0.071 & 2 / 0 & 5.78 & 8.66 \\
\hline
adder & 128 & 0.468 & 14 / 42 & 52.12 & 55.92 \\
adder & 256 & 0.441 & 14 / 42 & 52.12 & 55.92 \\
adder & 512 & 0.982 & 12 / 34 & 45.43 & 49.39 \\
adder & 1024 & 0.750 & 5 / 20 & 31.20 & 35.70 \\
\hline
w\_state & 128 & 0.156 & 27 / 0 & 23.27 & 25.71 \\
w\_state & 256 & 0.129 & 16 / 0 & 17.81 & 20.74 \\
w\_state & 512 & 0.218 & 9 / 0 & 13.63 & 16.99 \\
w\_state & 1024 & 0.244 & 7 / 0 & 12.24 & 15.79 \\
\bottomrule
\end{tabular}
}
\medskip

\footnotesize
\textit{Note:} BV, HWEA, and W-state use 70 qubits. The ripple-carry adder uses 72 qubits, including two carry qubits. QV Constraint represents the maximum Quantum Volume allowed per partition.
\end{table}

\subsubsection{Scheduler Ablation Study}
\label{subsec:sched_ablation}

\begin{figure*}[t]
    \centering
    \includegraphics[width=0.72\linewidth]{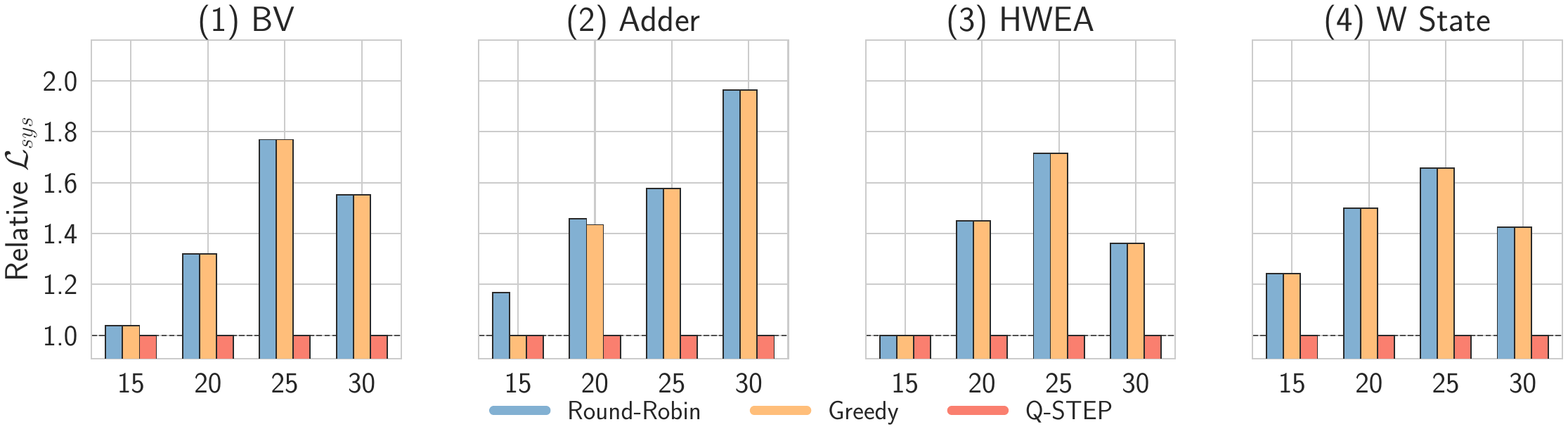}
    \caption{
    Ablation study of the scheduling module under a fixed circuit partition.
    Each column shows a 70-qubit benchmark circuit executed on a homogeneous four-worker system with varying per-worker capacity constraints (x-axis).
    We compare the proposed Q-STEP scheduler against Round-Robin and Greedy baselines.
    The y-axis reports the resulting circuit execution time normalized to Q-STEP, as absolute execution times vary by orders of magnitude across different capacity constraints.
    }

    \label{fig:scheduler}
\end{figure*}

To validate the effectiveness of the proposed scheduling heuristic (Algorithm~\ref{alg:scheduling}), we conduct an ablation study under a fixed circuit partitioning generated for a single worker. Fig.~\ref{fig:scheduler} compares \sol{}\ against two standard baselines---Round-Robin (RR) and Greedy assignment---on a homogeneous four-worker system, while varying the per-worker capacity constraint. This setup isolates the scheduler's ability to balance workload based on subcircuit spacetime volume ($N_P \times d_P$), independent of partition quality.

Across all benchmarks, \sol{}\ consistently matches or outperforms both baselines, achieving speedups of up to $\mathbf{1.96\times}$ (Adder, $K=30$), with a mean of $1.45\times$ against Round-Robin and $1.44\times$ against Greedy over the 16 configurations. When per-worker capacity constraints are high, resulting in fewer and larger subcircuits, \sol{}\ consistently outperforms Round-Robin (RR) and Greedy scheduling. In this regime, execution time is dominated by depth-heavy partitions, and \sol{}\ effectively mitigates bottlenecks by prioritizing and redistributing high-cost workloads.

As capacity constraints tighten and the circuit is decomposed into many smaller subcircuits, the performance gap narrows. In this fine-grained regime, RR and Greedy perform reasonably well due to natural load smoothing across workers. Even so, \sol{}\ remains competitive and never degrades performance, confirming that execution-aware scheduling is most beneficial when bottlenecks dominate system-level runtime.

\subsection{Scalability Analysis}
\label{subsec:scalability}

We extend the study to twelve circuits of 98--420 qubits (depth 10--2574, 194--3144
two-qubit gates), sweeping one axis at a time over 704 algorithm runs (medians over seeds; peak
memory measured on every run of Table~\ref{tab:scalability_width}). CutQC returns no solution at these sizes within 300\,s, as its MIP model grows with width and
two-qubit gate count. QAC exceeds its default search limits ($\gamma \le 1024$, 10{,}000
backjumps) on all 104 runs and falls back to a greedy plan of 6--644 gate cuts --- 90--105 on the
120-qubit BV circuit, where \sol{}\ uses 5--11 wire cuts --- and fails on the 395-qubit QuGAN
circuit. Its memory tracks the search rather than the circuit: 1.96--6.11\,GB where it returns a
plan, and more than our 13\,GB cap on the 341-qubit kNN and 360-qubit BV circuits, against
0.12--0.17\,GB for \sol{}\ and 0.10--0.13\,GB for FitCut; QAC needs 16--47$\times$ the memory of
\sol{}, and over 90$\times$ where it reaches the cap.

\begin{table}[htbp]
\renewcommand{\arraystretch}{0.90}
\centering
\caption{Algorithm runtime, $\log\mathcal{L}_{sys}$ and peak resident memory at constant
partition pressure (four workers, each of capacity $\lceil 0.25\,w \rceil$ for a circuit of width
$w$). QAC: one run, never converged, scored with the same model. Memory is the peak resident
set of a fresh process per run. $>$709: overflow. $^*$Killed at the 13\,GB memory cap, so the true
peak is at least 13\,GB and no plan was returned.}
\label{tab:scalability_width}
\small
\setlength{\tabcolsep}{2pt}
\resizebox{\columnwidth}{!}{%
\begin{tabular}{l rrr rrr rrr}
\toprule
 & \multicolumn{3}{c}{Runtime (s)} & \multicolumn{3}{c}{$\log\mathcal{L}_{sys}$} & \multicolumn{3}{c}{Memory (GB)} \\
\cmidrule(lr){2-4}\cmidrule(lr){5-7}\cmidrule(lr){8-10}
Circuit & \sol{} & FitCut & QAC & \sol{} & FitCut & QAC & \sol{} & FitCut & QAC \\
\midrule
BV-120    &  0.11 &   0.14 & 15.3 & 10.65 & 12.77 & 200.52 & 0.12 & 0.10 & 3.82 \\
BV-360    &  0.50 &   1.21 & cap$^*$ & 10.94 & 13.91 & cap$^*$ & 0.12 & 0.10 & $>$13$^*$ \\
Ising-98  &  0.55 &   0.98 & 13.0 &  9.82 & 12.01 &  12.71 & 0.12 & 0.10 & 1.96 \\
Ising-420 &  2.46 &   6.84 &  8.6 &  9.82 & 12.01 &  12.71 & 0.13 & 0.11 & 2.46 \\
kNN-129   &  2.45 &   6.83 & 17.8 & 11.50 & 14.37 & 426.42 & 0.13 & 0.11 & 3.17 \\
kNN-341   & 15.76 &  47.14 & 57.0 & 12.27 & 15.51 & $>$709 & 0.14 & 0.12 & $>$13$^*$ \\
QuGAN-111 &  7.35 &  19.92 & 22.8 & 34.90 & 41.23 & 663.12 & 0.13 & 0.11 & 6.11 \\
QuGAN-395 & 25.88 & 241.52 & fail & 33.56 & 64.56 &   fail & 0.17 & 0.13 & fail \\
\bottomrule
\end{tabular}
}
\end{table}

\textbf{Scaling with circuit width:} \sol{}\ has the lowest $\log\mathcal{L}_{sys}$ and time on every instance (Table~\ref{tab:scalability_width}). Its time advantage over FitCut grows with
connectivity rather than width, from 1.3$\times$ on the 120-qubit BV circuit to 9.3$\times$ on the
395-qubit QuGAN circuit; QAC takes 3--139$\times$ as long, with $\log\mathcal{L}_{sys}$ larger by
2.9 on Ising and by 190--628 elsewhere.

\begin{table}[htbp]
\renewcommand{\arraystretch}{0.90}
\centering
\caption{Per-circuit results with four-worker pools. Each cell gives \sol{}/FitCut, the median
over three seeds: $\log\mathcal{L}_{sys}$ in the first row of each circuit and algorithm runtime in
seconds in the second. Homogeneous: $W$ identical workers of capacity $K$. Heterogeneous: worker
capacities as listed.}
\label{tab:scaling_pools}
\scriptsize
\setlength{\tabcolsep}{0.75pt}
\resizebox{\columnwidth}{!}{%
\begin{tabular}{@{}ll rrrr rrr@{}}
\toprule
 & & \multicolumn{4}{c}{Homogeneous pool} & \multicolumn{3}{c}{Heterogeneous pool} \\
\cmidrule(lr){3-6}\cmidrule(lr){7-9}
Circuit & & $W{=}1$ & $W{=}2$ & $W{=}4$ & $W{=}8$ & [15,20,20,25] & [10,20,25,25] & [8,16,24,32] \\
\midrule
\multicolumn{9}{l}{\emph{Mid tier}, $K=20$ per worker} \\
BV-120 & $\log\mathcal{L}_{sys}$ & 14.3/20.0 & 13.6/19.3 & 13.0/18.6 & 12.5/18.1 & 11.4/15.8 & 11.1/16.0 & 11.0/13.8 \\
 & Time (s) & 0.1/0.1 & 0.1/0.2 & 0.1/0.2 & 0.2/0.2 & 0.1/0.2 & 0.1/0.2 & 0.1/0.2 \\
Ising-98 & $\log\mathcal{L}_{sys}$ & 12.1/14.8 & 11.4/14.1 & 10.8/13.5 & 10.4/13.4 & 9.8/12.1 & 10.2/12.1 & 9.1/10.7 \\
 & Time (s) & 0.2/0.5 & 0.2/0.5 & 0.2/0.5 & 0.3/0.5 & 0.3/0.5 & 0.3/0.5 & 0.3/0.5 \\
kNN-129 & $\log\mathcal{L}_{sys}$ & 15.9/20.1 & 15.2/19.4 & 14.6/18.9 & 14.1/18.3 & 13.3/16.9 & 13.2/16.2 & 12.9/15.7 \\
 & Time (s) & 2.0/7.6 & 2.1/7.4 & 2.6/7.3 & 5.2/7.6 & 1.8/4.7 & 2.7/5.9 & 2.1/5.3 \\
QuGAN-111 & $\log\mathcal{L}_{sys}$ & 46.8/55.4 & 46.1/54.7 & 46.0/54.1 & 46.0/54.1 & 35.9/41.2 & 36.3/41.4 & 30.8/40.0 \\
 & Time (s) & 3.9/20.9 & 4.1/20.7 & 3.9/21.3 & 3.9/20.7 & 4.4/21.4 & 4.3/22.2 & 4.2/22.2 \\
\midrule
\multicolumn{6}{l}{\emph{Large tier}, $K=30$ per worker} & [30,40,40,50] & [20,40,50,50] & [16,32,48,64] \\
BV-360 & $\log\mathcal{L}_{sys}$ & 21.1/33.6 & 20.4/32.9 & 19.7/32.2 & 19.1/31.5 & 14.9/20.7 & 14.9/18.7 & 13.8/18.0 \\
 & Time (s) & 0.4/1.3 & 0.3/1.3 & 0.5/1.4 & 0.8/1.3 & 0.4/1.3 & 0.4/1.3 & 0.5/1.3 \\
Ising-420 & $\log\mathcal{L}_{sys}$ & 22.3/32.8 & 21.6/32.1 & 21.0/31.4 & 20.5/30.8 & 15.3/20.9 & 14.3/20.2 & 12.9/18.0 \\
 & Time (s) & 1.1/8.9 & 1.0/8.9 & 1.7/12.6 & 2.5/18.6 & 2.7/12.7 & 3.6/18.2 & 4.1/18.6 \\
kNN-341 & $\log\mathcal{L}_{sys}$ & 21.7/29.4 & 21.0/28.7 & 20.3/28.0 & 19.8/27.5 & 16.4/20.9 & 15.6/20.2 & 15.2/18.0 \\
 & Time (s) & 3.5/19.9 & 3.6/20.2 & 4.3/21.8 & 6.7/20.5 & 5.0/21.3 & 6.7/22.2 & 11.0/38.0 \\
QuGAN-395 & $\log\mathcal{L}_{sys}$ & 81.9/101.4 & 81.3/100.7 & 80.6/100.0 & 80.0/99.7 & 57.0/65.5 & 54.9/64.8 & 46.1/65.0 \\
 & Time (s) & 20.6/282.8 & 18.5/291.4 & 21.3/305.1 & 22.2/287.2 & 29.3/305.5 & 29.3/287.7 & 32.2/281.9 \\
\bottomrule
\end{tabular}
}
\end{table}

\textbf{Scaling with worker count and heterogeneity:} Table~\ref{tab:scaling_pools} reports
every circuit under one to eight identical workers and under three heterogeneous pools of the same
total capacity. For every circuit, \sol{}'s $\log\mathcal{L}_{sys}$ decreases or stays level as
workers are added, and the most uneven pool gives its lowest value, because one large worker can
host a wide partition that uniform workers cannot. \sol{}\ attains a lower $\log\mathcal{L}_{sys}$
than FitCut in every cell, by 1.6 to 19.7, and plans faster in all but one (BV-120 with eight
workers, 0.17 against 0.15\,s), by up to 15.8$\times$.

\textbf{Scaling with capacity:} With four identical workers and the per-worker capacity
tightened from $K=30$ to 15 (mid tier) or from 60 to 20 (large tier), no circuit's
$\log\mathcal{L}_{sys}$ decreases for either algorithm, and \sol{}'s remains lower at every capacity. At the
tightest large-tier capacity the 360-qubit BV circuit yields a partition wider than any worker in two
of three \sol{}\ seeds and all three FitCut seeds. These runs are recorded as infeasible.

\subsection{End-to-End Hardware Execution Case Study}
\label{subsec:e2e_hardware}

\begin{figure*}[t]
\centering
\includegraphics[width=0.8\linewidth]{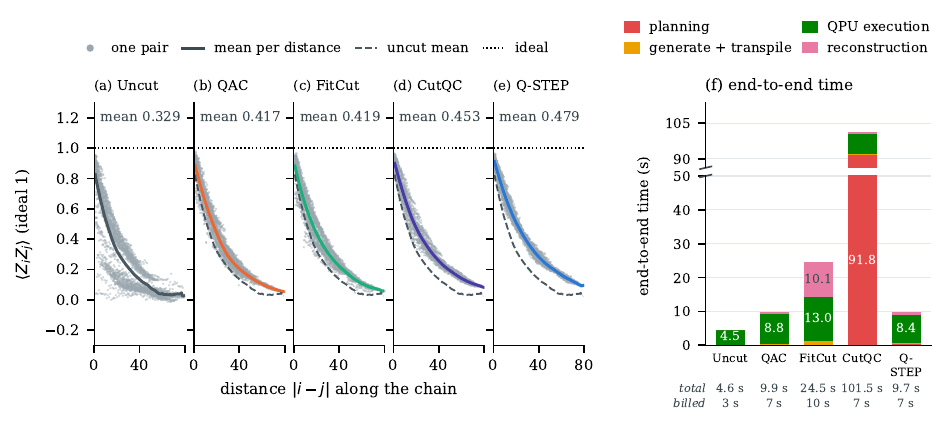}
\caption{End-to-end execution of GHZ-80 on \texttt{ibm\_fez}. Panels (a)--(e) show all
$3{,}160$ pairwise correlations $\langle Z_iZ_j\rangle$ against qubit separation for the
uncut circuit and the plans produced by QAC, FitCut, CutQC and \sol{}. Points are individual
pairs, solid curves are means at each separation, the dashed curve is the uncut mean. Panel (f) decomposes end-to-end time into planning, circuit
generation and transpilation, QPU execution, and reconstruction; Billed QPU seconds are reported separately.}
\label{fig:ghz80_e2e}
\end{figure*}

We use GHZ-80 as an end-to-end hardware case study because its ideal two-qubit
correlations satisfy $\langle Z_iZ_j\rangle=1$ for every pair, which exposes how correlation
degrades with separation along the chain. We execute the circuit uncut and execute the plans
produced by QAC, FitCut, CutQC and \sol{}\ on \texttt{ibm\_fez}. Each cut workload is carried
through planning, circuit generation and transpilation, QPU execution, and reconstruction.
The uncut circuit provides a hardware reference, although its transpiled width--depth volume
is $2.7\times$ the calibrated budget $V_w$ of Section~\ref{subsec:vw_calibration}. Figure~\ref{fig:ghz80_e2e} reports the uncut, QAC, FitCut and CutQC with width limits of 30, and \sol{}\ execution with $V_w=3{,}600$. The uncut job uses 2{,}048 shots; every submitted circuit in
the cut workloads uses 512 shots. Planning, circuit-generation, and reconstruction times are measured by local wall clock; QPU execution time is taken from the IBM job metadata. 

The case study tests the complete workflow on one IBM QPU by evaluating how closely the reconstructed pairwise correlations match the ideal values and by measuring QPU execution time. Figure~\ref{fig:ghz80_e2e}(a)--(e) reports the correlations, and panel (f) shows the measured times for planning, circuit preparation, QPU execution, and reconstruction. The pipeline time excludes queueing and reflects one selected execution per method. The public IBM cloud access available for this study did not provide a coordinated allocation of heterogeneous QPUs for a controlled comparison of concurrent schedules.

Panels (a)--(e) show that every execution retains strong nearest-neighbour correlation but
loses correlation over longer distances. The mean over all pairs is $0.329$ for the uncut
circuit, $0.417$ for QAC, $0.419$ for FitCut, $0.453$ for CutQC, and $0.479$ for \sol{}.
All four cut workloads also exceed the uncut reference for neighbouring pairs and for the endpoint pair: the mean over the 79 neighbouring
pairs is $0.826$, $0.887$, $0.883$, $0.899$, and $0.911$, respectively, while
$\langle Z_0Z_{79}\rangle$ is $0.025$, $0.054$, $0.058$, $0.083$, and $0.094$.

For these selected runs, all four cut plans yield higher pairwise correlations than the uncut hardware reference. \sol{} has the highest observed mean pairwise correlation. This comparison evaluates complete cut plans, and the separate width--depth calibration in Section~\ref{subsec:vw_calibration} examines the effect of depth on hardware feasibility.

Panel (f) reports a complementary cost result. The measured pipeline totals are $4.6$\,s
for the uncut circuit, $9.9$\,s for QAC, $24.5$\,s for FitCut, $101.5$\,s for CutQC, and
$9.7$\,s for \sol{}. The uncut circuit is fastest because it incurs no partitioning or
reconstruction cost, but it also has the weakest long-range correlations and violates the
calibrated width--depth budget. Among the cut workloads, \sol{}\ has the lowest total, close to
QAC; FitCut spends more time in QPU execution and reconstruction, while CutQC's total is
dominated by $91.8$\,s of planning. Billed QPU usage is $3$, $7$, $10$, $7$, and $7$\,s,
respectively. In this GHZ-80 case study, based on one selected execution per method, \sol{}\ combines the highest observed endpoint correlation with the lowest measured pipeline time among the cut workloads.

In the selected runs shown in panel (f), \sol{} took $8.36$\,s for QPU execution and $0.68$\,s for classical reconstruction. FitCut took $12.98$\,s and $10.14$\,s, respectively. The cut plan determines which fragment measurements must be collected and which terms must be combined. The time spent on reconstruction also depends on the classical resources available for that step.

\section{Conclusions and Future Work}
\label{sec:conclusion}

We presented \sol{}, an execution-aware framework for quantum circuit cutting on heterogeneous systems. The framework jointly considers partition-specific sampling overhead, a calibrated width--depth feasibility model, hardware capacity constraints, and job-level execution behavior.

At the core of \sol{}\ is a multilevel coarsen--refine optimization pipeline coupled with a makespan-driven scheduler. By leveraging partition-specific sampling bounds, a coupled width--depth feasibility model, and execution-aware workload distribution, \sol{}\ effectively balances subcircuit costs across available resources while avoiding over-fragmentation and system bottlenecks. Extensive evaluation across diverse benchmark circuits demonstrates that \sol~achieves sub-second optimization in 75\% of the evaluated cases and up to a 276$\times$ speedup in classical search time over QAC. The framework reduces modeled execution overhead by up to $10^{6.41}\times$ in single-worker scenarios and by an average of \textbf{8.59$\times$} relative to heterogeneity-blind partitioning on heterogeneous worker pools. Against the MinCap and MaxCap surrogates of the static \textit{Qiskit Addon Cutting} framework, the corresponding modeled improvements reach \textbf{17} and \textbf{10} orders of magnitude, respectively.

The heterogeneous-pool results assess modeled QPU load. The GHZ-80 case study evaluates reconstructed pairwise correlations and measured execution time on one IBM QPU. Across one selected execution per method, \sol{} achieves the highest observed mean pairwise correlation ($0.479$) and the shortest measured pipeline time among the cut workloads ($9.7$\,s, excluding queueing). The next hardware validation step is a controlled comparison of concurrent schedules on a coordinated heterogeneous QPU pool, using the same workload and estimation target and measuring both the concurrent QPU stage and the full pipeline.

Beyond quantitative improvements, this work highlights a broader system-level insight: the effectiveness of quantum circuit cutting is governed not only by the number of cuts, but by their structure, hardware feasibility, and execution orchestration. As quantum platforms evolve toward larger, heterogeneous, and cloud-based deployments, such execution-aware optimization will be essential for scaling quantum workloads beyond the limits of individual devices.

\section*{CRediT authorship contribution statement}
\textbf{Shuwen Kan:} Writing -- review \& editing, Writing -- original draft, Visualization, Validation, Software, Resources, Methodology, Investigation, Formal analysis, Data curation, Conceptualization.
\textbf{Panayiotis Christou:} Writing -- review \& editing, Validation, Investigation, Formal analysis, Conceptualization.
\textbf{Kaixun Hua:} Writing -- review \& editing, Supervision, Project administration, Formal analysis, Conceptualization.
\textbf{Samuel Stein:} Writing -- review \& editing, Supervision, Funding acquisition, Conceptualization.
\textbf{Rajkumar Buyya:} Writing -- review \& editing, Supervision, Resources, Project administration.
\textbf{Ying Mao:} Writing -- review \& editing, Writing -- original draft, Supervision, Project administration, Funding acquisition.

\section*{Declaration of Generative AI and AI-assisted technologies in the writing process}
During the preparation of this work the authors used ChatGPT to improve language and readability. After using this tool, the authors reviewed and edited the content as needed and take full responsibility for the content.

\section*{Declaration of competing interest}
The authors declare that they have no known competing financial interests or personal relationships that could have appeared to influence the work reported in this paper.

\section*{Acknowledgments}
This work was supported in part by the National Science Foundation under Grants 2329020, 2335788, and 2343535. This work was funded by the U.S. Department of Energy, Office of Science, National Quantum Information Science Research Center, Co-design Center for Quantum Advantage (C2QA) under contract number DE-SC0012704. The Pacific Northwest National Laboratory is operated by Battelle for the U.S. Department of Energy under Contract DE-AC05-76RL01830.

\section*{Data availability}
Data will be made available on request.

\bibliographystyle{model1-num-names}

\bibliography{cas-refs}

\end{document}